\RequirePackage[dvipsnames]{xcolor}
\documentclass[10pt, journal,twoside,web, twocolumn]{ieeecolor}
\usepackage{comment}

\def\BibTeX{{\rm B\kern-.05em{\sc i\kern-.025em b}\kern-.08em
    T\kern-.1667em\lower.7ex\hbox{E}\kern-.125emX}}
\usepackage{array}

\usepackage{generic}
\usepackage{cite}

\usepackage{amsmath,amssymb,amsfonts}
\usepackage{float}

\usepackage{booktabs}
\usepackage{adjustbox}
\usepackage{wrapfig}
\usepackage{lipsum}
\usepackage{amssymb}
\usepackage{amsmath}
\usepackage{siunitx}
\usepackage{mathtools}
\usepackage{multirow}

\let\labelindent\relax
\usepackage[inline]{enumitem}
\usepackage[ruled,vlined,linesnumbered,noend]{algorithm2e}
\usepackage[noend]{algpseudocode}
\usepackage{ifthen}
\usepackage{dsfont}
\usepackage{balance}
\usepackage{dirtytalk}
\usepackage{afterpage}
\usepackage{bm}
\usepackage{enumitem}

\usepackage{tabularx}

\allowdisplaybreaks

\newcommand{\diag}{\text{diag}}

\newcommand{\G}{\mathcal{G}}

\newtheorem{remark}{Remark}
\newtheorem{assumption}{Assumption}
\newtheorem{proposition}{Proposition}
\newtheorem{definition}{Definition}
\newtheorem{lemma}{Lemma}
\newtheorem{theorem}{Theorem}

\newtheorem{corollary}{Corollary}

\newcommand{\R}{\mathbb{R}}
\newcommand{\bw}{\mathbf{w}}
\newcommand{\bg}{\mathbf{g}}
\newcommand{\bz}{\mathbf{z}}
\newcommand{\br}{\mathbf{r}}
\newcommand{\bR}{\mathbf{R}}
\newcommand{\bh}{\mathbf{h}}
\newcommand{\blambda}{\boldsymbol{\lambda}}
\newcommand{\Kt}{\widetilde K}
\newcommand{\Tube}{\mathcal{T}}
\newcommand{\Nb}{\mathcal{N}}
\DeclareMathOperator{\col}{col}
\DeclareMathOperator{\blkdiag}{blkdiag}

\usepackage{tikz}
\usetikzlibrary{calc}

\usepackage[colorlinks=true,
raiselinks=true,
linkcolor=Sepia,
citecolor=MidnightBlue,
urlcolor=Sepia]{hyperref}

\makeatletter
\AtBeginDocument{%
  \def\@cite@out#1{%
    \begingroup
    \edef\CiteKey{\expandafter\@gobbletwo#1}%
    \hyper@linkstart{cite}{cite.\CiteKey}%
    \citeform{\csname #1\endcsname}%
    \hyper@linkend
    \endgroup
  }%
}
\makeatother

\begin{document}

\title{
Asymmetric Exponential Turnpike Behavior in Nonlinear Optimal Control through Localized Boundary Sensitivity
}
\author{Mainak Pal, \IEEEmembership{Student Member, IEEE}, Chih-Yuan Chiu, \IEEEmembership{Member, IEEE}, and Vijay Gupta, \IEEEmembership{Fellow, IEEE}
\thanks{M. Pal and V. Gupta are with the School of Electrical and Computer Engineering, Purdue University, West Lafayette, IN 47907, \{pal42,gupta869\}@purdue.edu. C.-Y. Chiu is with 
the School of Electrical and Computer Engineering, Georgia Institute of Technology, Atlanta, GA, cyc@gatech.edu. This work has been submitted to the IEEE for possible publication. Copyright may be transferred without notice, after which this version may no longer be accessible.}}

\maketitle
\thispagestyle{empty}

\setlength{\abovedisplayskip}{4pt plus 3pt minus 1pt}
\setlength{\belowdisplayskip}{\abovedisplayskip}
\setlength{\belowdisplayshortskip}{\abovedisplayskip}
\begin{abstract}
Long-horizon optimal trajectories often remain near an optimal steady state except near initial and terminal times, a phenomenon known as the turnpike property. 
For nonlinear problems, dissipativity- and sensitivity-based analyses rely on storage functions and auxiliary value function bounds or uniform conditioning along the solution, which are not verifiable a priori. 
Linearization-based analyses require local convexity and controllability, often violated in economic MPC. 
We prove a discrete-time exponential turnpike theorem using steady-state and boundary data without these requirements. 
We certify uniform well-conditioning across all horizon lengths via a matrix inequality allowing an indefinite Lagrangian Hessian, stabilizability, and initial and terminal block conditions. 
For sufficiently small boundary residuals, we establish a locally unique KKT point whose primal part is a strict local minimizer. 
Its steady-state deviation is bounded by two exponential terms with a common decay rate and amplitudes proportional to the initial and terminal residuals, separately quantifying asymmetric approach and departure durations. 
Numerical examples illustrate our results.
\end{abstract}

\section{Introduction}
\label{sec:introduction}

\IEEEPARstart{O}{ptimal} control problems with time-invariant dynamics and a time-invariant stage cost often exhibit the turnpike property~\cite{dorfman1958linear,mckenzie1976turnpike,gruene2019sensitivity,gruene2020exponential,gruene2021abstract}. Away from the two ends of the horizon, the optimal trajectory stays close to a steady state, and the transient behavior is confined to an \emph{approach phase} near the initial time and a \emph{departure phase} near the terminal time, with a \emph{plateau phase} in between. The property is useful because it describes the {structure} of the solution before the problem is solved. For example, it underlies the analysis of economic model predictive control (MPC)~\cite{gruene2013economic,angeli2012average,gruene2014asymptotic,faulwasser2018economic,rawlings2017model} and motivates temporal decomposition and horizon-coarsening schemes~\cite{xu2018exponentially,shin2023diffusing}, which partition the horizon into subproblems or reduce its temporal resolution, respectively. The property is most useful in its quantitative form through explicit exponential bounds on the deviation from the steady state at each time, whose amplitude and decay rate stay fixed as the horizon grows. Thus, it has been of great interest to obtain such bounds under increasingly weaker hypotheses and broader problem classes.

Existing exponential turnpike results for nonlinear problems utilize one of three proof strategies. Dissipativity-based arguments~\cite{gruene2013economic,damm2014exponential,gruene2016relation,kruegel2023local} assume knowledge of a storage function satisfying a strict dissipativity inequality relative to the steady state. With a further assumption of a bound on an auxiliary value function, exponentially decaying estimates can also be obtained. However, neither the storage function nor this bound is available from the problem data in advance, and the resulting constants are usually given by existence statements. Sensitivity-based arguments~\cite{na2020exponential,shin2021controllability,shin2022sensitivity} show that the effect of a perturbation decays exponentially with the time separation when the optimality system is uniformly well-conditioned. However, they assume this conditioning along the solution of the problem itself. Since standard second-order conditions do not imply this conditioning, this assumption cannot be verified \textit{a priori}. Our work is closest to linearization-based arguments~\cite{porretta2013long,trelat2015turnpike} that use data at the steady state alone. However, such methods typically require convexity around the steady state and controllability of the linearization, and have been developed mainly in continuous time. These requirements are often violated in economic MPC problems, where the stage cost plus the multiplier-weighted dynamics can be nonconvex, and the plant can have stable modes that 
are not reachable.

In this paper, we show that none of these requirements is needed. We consider discrete-time nonlinear optimal control problems. Our key observation is that repeating a steady-state primal-dual pair satisfies the optimality (KKT) conditions of the finite-horizon problem at every interior stage, with only the two boundary stages violated. The finite-horizon solution is, therefore, the response of the optimality system to two boundary residuals, one due to the initial state differing from the steady state and one due to the gradient of the terminal penalty at the steady state differing from the steady-state multiplier. This reduces a turnpike estimate to (i) showing that the KKT matrix linearized at the repeated steady state has an inverse that is bounded, with exponentially decaying off-diagonal blocks, uniformly in the horizon length, and to (ii) controlling the linearization error on an explicit neighborhood of the repeated steady state. We show that the former can be certified using problem data at the steady state and the two boundary stages. The certificate combines a matrix inequality that tolerates an indefinite Lagrangian Hessian, stabilizability of the linearized dynamics rather than controllability, and conditions on the initial and terminal blocks. 

Specifically, our main contributions are as follows.
\begin{enumerate}
\item \emph{A certificate checked from steady-state and boundary data.} For discrete-time nonlinear nonconvex problems, we provide conditions on the steady-state block and the two boundary blocks under which the KKT matrix at the repeated steady state is invertible, with an inverse  bounded uniformly in the horizon length and with exponentially decaying blocks from the diagonal. The conditions are a matrix inequality with a storage matrix, which tolerates an indefinite Lagrangian Hessian, stabilizability of the linearized dynamics in place of controllability, and curvature conditions on the initial and terminal blocks. The decay rate and all constants are explicit in the data (Prop. \ref{prop:kkt_decay}).
\item \emph{Existence, local optimality, and a two-tail turnpike bound.} We use a contraction argument on a weighted ball around the repeated steady state to show that, if the initial and terminal residuals are below an explicit threshold, the finite-horizon problem has a locally unique KKT point. Further, this point is a strict local minimizer by a KKT inertia argument. Thus, the proximity of the solution to the steady state does not need to be assumed and can instead be obtained as a consequence of the initial state being close to the steady state and the terminal-penalty gradient being close to the steady-state multiplier (Thm. \ref{thm:existence}). The deviation of this solution from the steady state is bounded by two exponentially decaying terms with a common rate, whose amplitudes are proportional to the initial and terminal residuals separately (Thm. \ref{thm:turnpike}). For linear--quadratic problems, the two-tail bound holds at the decay rate certified in the first contribution and for all initial and terminal data, without a proximity condition (Cor. \ref{cor:lq}).
\item \emph{Asymmetric approach and departure phases.} From the two-tail bound, we derive the widths of the approach and departure phases for a given tolerance. Each width grows logarithmically in the inverse tolerance, depends only on its own residual, and is independent of the horizon. Their difference is $\Theta\ln(\|r_N\|/\|r_0\|)$, where $\Theta$ is the decay length, and a plateau exists once the horizon exceeds an explicit critical value. The number of time steps at which the trajectory is farther than the tolerance from the steady state is bounded by an explicit constant independent of $N$, and these steps lie in two windows at the ends of the horizon. This is the counting form of the turnpike property with explicit constants (Thm. \ref{thm:arc_law}). A phase disappears from the bound when its residual vanishes, for example the departure phase when $\nabla\phi_N(\bar x)=\bar\lambda$. Further, the guaranteed widths scale with the condition number of the steady-state KKT matrix, and a faster certified rate requires a smaller radius of validity (Prop. \ref{prop:conditioning}). This ties the length of the transients to the curvature and stabilizability margins in the certificate.
\item \emph{A constructive storage matrix.} The storage matrix in the certificate is the Hessian of a storage function. If the infinite-horizon value function is smooth, with a stabilizing optimal feedback and positive-definite input curvature, then its Hessian at the steady state, corrected by a small Lyapunov term for the closed-loop linearization, satisfies the matrix inequality. It also gives the terminal-block condition for terminal penalties that dominate it (Prop. \ref{prop:value_storage}). This connects the certificate to dissipativity-based analyses, where a storage function is assumed.
\end{enumerate}
We note that global optimality for general nonconvex stage costs is not addressed in our work.

\emph{\textbf{Related Work.}} Turnpike concepts originated in mathematical economics~\cite{ramsey1928mathematical,vonneumann1945model,dorfman1958linear,mckenzie1976turnpike} and were later developed in optimal control~\cite{carlson1991infinite,zaslavski2006turnpike}; see the surveys~\cite{faulwasser2022turnpike,geshkovski2022turnpike,trelat2025turnpike}. Three strategies to prove such properties have emerged.

The first is a linearization-based strategy. It assumes conditions on the linearization at the steady state and analyzes the extremal equations of the Pontryagin maximum principle, relating turnpike behavior to the contracting and expanding directions of the linearized extremal system, typically through Riccati techniques or exponential dichotomies~\cite{wilde1972dichotomy,anderson1987optimal,rao1999dichotomic,breiten2020turnpike,sakamoto2021turnpike,trelat2023linear}. For nonlinear problems, the closest results to ours are the continuous-time estimates of~\cite{trelat2015turnpike}. They linearize the extremal system at the steady state, assume a strong Legendre-type convexity condition and Kalman controllability, and give a symmetric bound for small boundary data. Extensions treat infinite-dimensional systems~\cite{porretta2013long,trelat2018steady}, and~\cite{trelat2018steady} relaxes controllability to stabilizability. We also linearize at the steady state and control the nonlinearity through the size of the boundary data. We differ in how the decay is obtained. We derive it from the conditioning of the finite-horizon KKT matrix, certified by a matrix inequality, instead of a Riccati equation or a dichotomy. This allows us to consider discrete time, a nonconvex stage Lagrangian, explicit constants, an explicit neighborhood of validity, and separate amplitudes for the two ends. For linear--quadratic problems, the sharp decay rate in the literature is given by the Riccati equation. Our rate is instead a certified bound computed from the problem data and is, in general, conservative.

The second is the sensitivity-based strategy, which studies temporal localization by characterizing how a perturbation of the optimality equations at one time step changes the solution at another. This effect decays exponentially with the time separation when the optimality system is uniformly well-conditioned, in continuous time~\cite{gruene2019sensitivity,gruene2020exponential,gruene2021abstract} and in discrete-time dynamic optimization~\cite{xu2018exponentially,na2020exponential,shin2021controllability,shin2022sensitivity}. The core assumption here is uniform conditioning of the optimality system along a solution. The exponential off-diagonal decay of inverses of uniformly conditioned banded matrices~\cite{demko1984decay} provides the corresponding matrix estimate. For nonlinear discrete-time problems, the conditioning is usually assumed at a reference solution or on the problem data, with decay constants expressed through bounds on Hessian and Jacobian blocks, and the region of validity of the linearization is described by existence statements or unquantified neighborhoods~\cite{na2020exponential,shin2021controllability,shin2022sensitivity}. We use the endpoint-residual mechanism of~\cite{gruene2021abstract} and the decay of sensitivity under uniform conditioning. 
We add hypotheses for that conditioning which can be checked at the steady state and the two boundary stages, provide an explicit neighborhood of validity, and treat the two boundary contributions separately.

The third is the dissipativity-based strategy, which relates turnpike behavior to strict dissipativity~\cite{willems1972dissipative} of the problem with respect to the optimal steady state~\cite{gruene2013economic,gruene2016relation,faulwasser2017turnpike,gruene2018turnpike} by assuming a storage function. It applies to nonlinear problems with initial states in a given set. It gives the counting form of the turnpike property, which bounds, independently of the horizon, the number of time steps at which the optimal trajectory lies outside a neighborhood of the steady state. Exponential estimates require, in addition, a bound on an auxiliary value function~\cite{damm2014exponential}, and local counting-type results have been obtained in~\cite{kruegel2023local}. Cost-based arguments can also bound the part of the objective contributed by interior subintervals, including for problems with pointwise state and control constraints~\cite{gugat2021interior}. Our curvature condition is a local, matrix form of strict dissipativity with a quadratic storage function. Unlike a dissipativity inequality along trajectories, it is checked at a single point, which allows us to make the constants explicit. However, the price is that our estimates are local. In our local setting, Thm. \ref{thm:arc_law} gives the counting form with an explicit constant, and Prop. \ref{prop:value_storage} shows  how a storage matrix can be obtained from the value function.

\emph{\textbf{Organization.}} Sec.~\ref{sec:setup} formulates the problem, presents the repeated steady-state sequence and its boundary residuals, and states our standing assumptions. Sec.~\ref{sec:kkt_structure} gives conditions on the steady-state block and the two boundary blocks that make the KKT matrix uniformly well-conditioned and shows that the blocks of its inverse decay exponentially away from the diagonal, uniformly in the horizon length. Sec.~\ref{sec:turnpike} proves the two-tail turnpike estimate and establishes existence, local uniqueness, and local optimality of the finite-horizon solution under sufficiently small boundary residuals. Sec.~\ref{sec:arcs} converts the estimate into 
bounds for
the approach and departure 
phase lengths,
a critical horizon for a nonempty plateau, and the effect of the terminal penalty and conditioning. Sec.~\ref{sec:value} constructs a storage matrix for the certificate from the value function. Sec.~\ref{sec:numerics} presents numerical experiments, and Sec.~\ref{sec:conclusion} concludes and presents promising future research directions. We defer technical proofs and auxiliary lemmas to App.~\ref{app:prop_ulicq}--\ref{app:prop_value}.

\emph{\textbf{Notation.}} We write $\col(a_1,\dots,a_p)\coloneqq[a_1^\top,\dots,a_p^\top]^\top$, and use $\|\cdot\|$ for the Euclidean (for vectors) or induced spectral (for matrices) norm. For $M\in\R^{p\times q}$, $\sigma_{\min}(M)$ denotes the smallest of its $\min\{p,q\}$ singular values. 
For symmetric matrices $M$ and $M'$, $\lambda_{\min}(\cdot)$ denotes the smallest eigenvalue, and $M\succeq M'$ means $M-M'$ is positive semidefinite. We use $I_n$ for the $n\times n$ identity and $\blkdiag(M_1,\dots,M_p)$ for the block-diagonal matrix with blocks $M_i$. For a block matrix $M$, $[M]_{ij}$ denotes its $(i,j)$ block. For a differentiable map $\Psi$, $D\Psi$ denotes its Jacobian. For a scalar differentiable map $\psi$, $\nabla\psi\coloneqq(D\psi)^\top$ and $\nabla^2\psi$ denote its gradient and Hessian, while $\nabla_{y_1}\psi$ and $\nabla^2_{y_1y_2}\psi$ denote partial derivatives. Boldface denotes quantities stacked over the horizon. For primal-dual variables, a superscript $\star$ identifies the chosen finite-horizon KKT solution, with dependence on $N$ suppressed, while an overbar identifies the chosen steady-state KKT point, its repeated sequence, or a Jacobian or Hessian evaluated at the steady state.

\section{Problem Formulation}
\label{sec:setup}
This section formulates the problem and shows that repeating a steady-state primal-dual pair satisfies the KKT conditions of the finite-horizon problem at every interior stage, with violations only at the two horizon ends. Sec.~\ref{sec:problem} states the problem and its KKT conditions. Sec.~\ref{sec:steady} defines the steady state, its repeated sequence, and the two boundary residuals. 

\subsection{Finite-Horizon Problem and KKT Matrix}
\label{sec:problem}
We consider a nonlinear discrete-time optimal control problem over $N$ time steps. The state $x_k\in\R^n$ and the input $u_k\in\R^m$ at time $k$ evolve according to
\begin{equation}
  \label{eq:dynamics}
  x_{k+1}=f(x_k,u_k),
\end{equation}
where $f:\R^n\times\R^m\to\R^n$ and the initial state $x_0\in\R^n$ is given. The stage cost is $\ell:\R^n\times\R^m\to\R$, and the terminal penalty for horizon $N\in\mathbb N$ is $\phi_N:\R^n\to\R$. The finite-horizon optimal control problem is, thus, given by
\begin{equation}
  \label{prob:P}
  \tag{P}
  \begin{aligned}
    \min_{u_0,\dots,u_{N-1}}\ &\sum_{k=0}^{N-1}\ell(x_k,u_k)+\phi_N(x_N)\\
    \text{s.t.}\ &\eqref{eq:dynamics},\quad 0\le k\le N-1.
  \end{aligned}
\end{equation}
The dynamics, the stage cost, and the initial state do not depend on $N$, whereas the terminal penalty may. We are interested in the solutions of~\eqref{prob:P} as $N$ grows.

Let $g(x,u,x^+)\coloneqq f(x,u)-x^+$ and $g_k\coloneqq g(x_k,u_k,x_{k+1})$. We attach the multiplier $\lambda_{k+1}\in\R^n$ to the constraint $g_k=0$ and stack the decision variables and the multipliers to define
\begin{subequations}
  \label{eq:stacked}
  \begin{align}
  \bw&\coloneqq\col(u_0,x_1,u_1,\dots,x_{N-1},u_{N-1},x_N)\in\R^{N(n+m)}, \label{eq:stacked_w}\\
  \blambda&\coloneqq\col(\lambda_1,\dots,\lambda_N)\in\R^{Nn}. \label{eq:stacked_lambda}
  \end{align}
\end{subequations}
Setting $J(\bw)\coloneqq\sum_{k=0}^{N-1}\ell(x_k,u_k)+\phi_N(x_N)$ and $\bg(\bw)\coloneqq\col(g_0,\dots,g_{N-1})$, we can compactly write ~\eqref{prob:P} as
\begin{equation*}
  \begin{aligned}
    \min_\bw\ &J(\bw)\\
    \text{s.t.}\ &\bg(\bw)=0.
  \end{aligned}
\end{equation*}
The Lagrangian of this problem is given by
\begin{equation}
  \label{eq:lagrangian}
  \mathcal L(\bw,\blambda)=\sum_{k=0}^{N-1}\bigl[\ell(x_k,u_k)+\lambda_{k+1}^\top g_k\bigr]+\phi_N(x_N),
\end{equation}
and the KKT conditions are given by
\begin{equation}
  \label{eq:kkt}
  \nabla\mathcal L(\bw,\blambda)=\begin{bmatrix}\nabla J(\bw)+D\bg(\bw)^\top\blambda\\ \bg(\bw)\end{bmatrix}=0.
\end{equation}
Each block $g_k$ contains the term $-x_{k+1}$. Thus, the columns of $D\bg(\bw)$ associated with $x_1,\dots,x_N$ form a block lower-triangular matrix with diagonal blocks $-I_n$. This implies that $D\bg(\bw)$ has full row rank at every $\bw$ and every local minimizer of~\eqref{prob:P} satisfies~\eqref{eq:kkt} with a unique multiplier.

Problem~\eqref{prob:P} may admit several KKT points. For each $N$, we fix one of them, $(\bw^\star,\blambda^\star)$, with states $x_k^\star$, inputs $u_k^\star$, and multipliers $\lambda_k^\star$, and set $x_0^\star\coloneqq x_0$. In the sequel, we call this choice
the fixed KKT point. 
While this choice depends on $N$, we suppress this dependence for notational ease.
We note that this point need not be a local or a global minimizer.

\begin{assumption}[Regularity and Terminal Hessian Bound]
  \label{assum:regularity}
  The maps $f$, $\ell$, and $\phi_N$ are twice continuously differentiable, and there exists a constant $M_\phi\ge0$, independent of $N$, such that $\|\nabla^2\phi_N(\bar x)\|\le M_\phi$ for all $N$, where $\bar x$ is the steady state fixed in Sec. \ref{sec:steady}.
\end{assumption}

Since $f$ and $\ell$ do not depend on $N$, only the terminal penalty requires a uniform bound. Unlike sensitivity analyses that impose uniform bounds along the finite-horizon solution $(\bw^\star,\blambda^\star)$~\cite{na2020exponential,shin2022sensitivity}, Assumption~\ref{assum:regularity} involves only the problem data evaluated at the steady state $\bar x$ and can be checked a~priori, before solving~\eqref{prob:P}.

\subsection{Steady State and Boundary-Localized Residual}
\label{sec:steady}

The reference for the turnpike is a steady state, defined by the static problem:
\begin{equation}
  \label{prob:Ps}
  \tag{P$_\mathrm{s}$}
  \begin{aligned}
    \min_{(x,u)}\ &\ell(x,u)\\
    \text{s.t.}\ &x=f(x,u).
  \end{aligned}
\end{equation}
We can now write down the KKT conditions of~\eqref{prob:Ps}.
\begin{definition}[Steady-state KKT Point]
  \label{def:steady}
  A triple $(\bar x,\bar u,\bar\lambda)\in\R^n\times\R^m\times\R^n$ is a \emph{steady-state KKT point} if
\begin{subequations}
    \label{eq:steady_kkt}
    \begin{align}
    \nabla_x\ell(\bar x,\bar u)+D_xf(\bar x,\bar u)^\top\bar\lambda-\bar\lambda&=0, \label{eq:steady_kkt_x}\\
    \nabla_u\ell(\bar x,\bar u)+D_uf(\bar x,\bar u)^\top\bar\lambda&=0, \label{eq:steady_kkt_u}\\
    f(\bar x,\bar u)-\bar x&=0. \label{eq:steady_kkt_f}
    \end{align}
\end{subequations}
  The pair $(\bar x,\bar u)$ is then called a \emph{steady state} and $\bar\lambda$ its multiplier.
\end{definition}
If $(\hat x,\hat u)$ is a local minimizer of~\eqref{prob:Ps} and $\mathrm{rank}\,[D_xf(\hat x,\hat u)-I_n,\ D_uf(\hat x,\hat u)]=n$ (which holds when the linearization at $(\hat x,\hat u)$ is stabilizable), $(\hat x,\hat u)$ is the primal part of a steady-state KKT point. We fix any one steady-state KKT point $(\bar x,\bar u,\bar\lambda)$ and note that it depends only on $f$ and $\ell$, not on $N$.

To compare the fixed KKT point with the steady state, we reorder variables and equations by time. 
First, we define \textit{stage vectors} via:
\begin{subequations}
  \label{eq:stage_vectors}
  \begin{align}
  z_0&\coloneqq(u_0,\lambda_1), \label{eq:stage_z0}\\
  z_k&\coloneqq(x_k,u_k,\lambda_{k+1}),\quad 1\le k\le N-1, \label{eq:stage_zk}\\
  z_N&\coloneqq x_N, \label{eq:stage_zN}
  \end{align}
\end{subequations}
Note that the state $x_0$ does not appear in $z_0$. Let $\bz\coloneqq\col(z_0,\dots,z_N)$. There exists a permutation matrix $\Pi$ such that $\bz=\Pi\col(\bw,\blambda)$. We write $\bz^\star\coloneqq\Pi\col(\bw^\star,\blambda^\star)$, with blocks $z_k^\star$, for the fixed KKT point in this ordering. Reordering~\eqref{eq:kkt} in the same way yields the {stage-wise KKT residual} $\bR(\bz)\coloneqq\col(R_0(\bz),\dots,R_N(\bz))$ with $R_N(\bz)\coloneqq\nabla\phi_N(x_N)-\lambda_N$,
\begin{equation}
  \label{eq:stage_residual}
  \begin{aligned}
  R_0(\bz)&\coloneqq\begin{bmatrix}\nabla_u\ell(x_0,u_0)+D_uf(x_0,u_0)^\top\lambda_1\\ f(x_0,u_0)-x_1\end{bmatrix},\\
  R_k(\bz)&\coloneqq\begin{bmatrix}\nabla_x\ell(x_k,u_k)+D_xf(x_k,u_k)^\top\lambda_{k+1}-\lambda_k\\ \nabla_u\ell(x_k,u_k)+D_uf(x_k,u_k)^\top\lambda_{k+1}\\ f(x_k,u_k)-x_{k+1}\end{bmatrix}
  \end{aligned}
\end{equation}
for $1\le k\le N-1$. The rows of $R_k$ are the partial gradients of $\mathcal L$ with respect to the entries of $z_k$, in the same order. Hence $\bR(\Pi\col(\bw,\blambda))=\Pi\nabla\mathcal L(\bw,\blambda)$, so that $\bR(\bz^\star)=0$.

\begin{remark}
\label{remark:nb}
By~\eqref{eq:stage_residual}, $R_k$ depends on $\bz$ only through $z_j$ with $j\in\Nb(k)\coloneqq\{j\in\{0,\dots,N\}:|j-k|\le1\}$ and is thus localized in time. 
\end{remark}

Repeating the steady-state KKT point at every time yields the {repeated steady sequence} $\bar\bz\coloneqq\col(\bar z_0,\dots,\bar z_N)$, with $\bar z_0\coloneqq(\bar u,\bar\lambda)$, $\bar z_k\coloneqq(\bar x,\bar u,\bar\lambda)$ for $1\le k\le N-1$, and $\bar z_N\coloneqq\bar x$. For $\delta>0$, we define
\begin{equation}
  \label{eq:tube}
  \Tube_\delta\coloneqq\bigl\{\bz:\|z_k-\bar z_k\|\le\delta,\ k=0,\dots,N\bigr\}.
\end{equation}
In general, $\bar\bz$ is not a KKT point of~\eqref{prob:P}, because the initial state $x_0$ may differ from $\bar x$ and the terminal gradient $\nabla\phi_N(\bar x)$ may differ from $\bar\lambda$. Its violation of the KKT conditions is the \emph{steady residual} $\br\coloneqq\bR(\bar\bz)=\col(r_0,\dots,r_N)$.

\begin{lemma}[Boundary-Localized Residual]
  \label{lem:boundary_residual}
  The steady residual $\br=\bR(\bar\bz)$ is supported only on the two boundary stages with
  \begin{equation}
  \label{eq:boundary_residuals}
      r_{k}=
      \begin{cases}
          \begin{bmatrix}\nabla_u\ell(x_0,\bar u)+D_uf(x_0,\bar u)^\top\bar\lambda\\ f(x_0,\bar u)-\bar x\end{bmatrix} & k=0\\
          0 & 1\le k\le N-1\\
          \nabla\phi_N(\bar x)-\bar\lambda & k=N.
      \end{cases}
  \end{equation}
\end{lemma}
\begin{proof}
For $1\le k\le N-1$, $R_k(\bar\bz)$ is evaluated at $(x_k,u_k,\lambda_k,\lambda_{k+1},x_{k+1})=(\bar x,\bar u,\bar\lambda,\bar\lambda,\bar x)$. Thus, its rows are the left-hand sides of~\eqref{eq:steady_kkt} and vanish. For $k=0$, $R_0(\bar\bz)$ is evaluated at $(x_0,u_0,\lambda_1,x_1)=(x_0,\bar u,\bar\lambda,\bar x)$, which gives the formula for $r_0$. For $k=N$, $R_N(\bar\bz)$ is evaluated at $(x_N,\lambda_N)=(\bar x,\bar\lambda)$, which gives the formula for $r_N$.
\end{proof}
We note that $r_0=0$ when $x_0=\bar x$, and $r_N=0$ when $\nabla\phi_N(\bar x)=\bar\lambda$.

Rather than linearizing~\eqref{eq:kkt} at the \underline{unknown} finite-horizon solution $(\bw^\star,\blambda^\star)$, we linearize it at the repeated steady state. Let $\bar\bw\coloneqq\col(\bar u,\bar x,\bar u,\dots,\bar x,\bar u,\bar x)\in\R^{N(n+m)}$ and $\bar\blambda\coloneqq\col(\bar\lambda,\dots,\bar\lambda)\in\R^{Nn}$ be the stacked repeated steady-state primal and dual vectors, so that $\bar\bz=\Pi\col(\bar\bw,\bar\blambda)$. The resulting {steady-state KKT matrix} is given by 
\begin{equation}
  \label{eq:KKT_matrix}
  \bar K\coloneqq\nabla^2\mathcal L(\bar\bw,\bar\blambda)=\begin{bmatrix}\bar H&\bar A^\top\\\bar A&0\end{bmatrix},
\end{equation}
where $\bar H\coloneqq\nabla^2_{\bw\bw}\mathcal L(\bar\bw,\bar\blambda)$ and $\bar A\coloneqq D\bg(\bar\bw)$.  In the stage-wise ordering, we have 
\begin{equation}
  \label{eq:Ktilde}
  \Kt\coloneqq D\bR(\bar\bz)=\Pi\bar K\Pi^\top.
\end{equation}
We partition $\Kt$ according to the stage vectors, so that $[\Kt]_{ij}\in\R^{d_i\times d_j}$ is the block that relates $z_i$ and $z_j$, where $d_i$ is the dimension of $z_i$.
Let $\bar F\coloneqq D_xf(\bar x,\bar u)$, $\bar G\coloneqq D_uf(\bar x,\bar u)$, and $G_0\coloneqq D_uf(x_0,\bar u)$, and define the horizon-independent derivative bound
\begin{equation}
  \label{eq:Mf_bound}
  M_f\coloneqq\max\bigl\{\|\bar F\|,\|\bar G\|,\|G_0\|\bigr\}.
\end{equation}
For $\delta\bw$ partitioned analogously to $\bw$ into blocks $\delta u_k$ and $\delta x_k$ with $\delta x_0\coloneqq0$, we can write 
\begin{subequations}
  \label{eq:A_blocks}
  \begin{align}
  (\bar A\,\delta\bw)_0&=G_0\delta u_0-\delta x_1, \label{eq:A_blocks_0}\\
  (\bar A\,\delta\bw)_k&=\bar F\delta x_k+\bar G\delta u_k-\delta x_{k+1},\quad 1\le k\le N-1. \label{eq:A_blocks_k}
  \end{align}
\end{subequations}
In other words, $\ker\bar A$ consists of the perturbations that obey the dynamics linearized at $(x_0,\bar u)$ at stage $0$ and at $(\bar x,\bar u)$ at every interior stage.

Moreover, $\bar H=\blkdiag(\bar H_0,\bar H_{\mathrm{ss}},\dots,\bar H_{\mathrm{ss}},\bar H_N)$ with
\begin{subequations}
  \label{eq:H_blocks}
  \begin{align}
  \bar H_0&\coloneqq\nabla^2_{uu}\bigl[\ell+\bar\lambda^\top f\bigr](x_0,\bar u), \label{eq:H_blocks_0}\\
  \bar H_{\mathrm{ss}}&\coloneqq\nabla^2\bigl[\ell+\bar\lambda^\top f\bigr](\bar x,\bar u), \label{eq:H_blocks_ss}\\
  \bar H_N&\coloneqq\nabla^2\phi_N(\bar x). \label{eq:H_blocks_N}
  \end{align}
\end{subequations}
Every interior block of $\bar K$ is, therefore, constant and determined solely by the steady state $(\bar x,\bar u,\bar\lambda)$, while only the two boundary blocks depend on $x_0$ and $\phi_N$.

By Lemma~\ref{lem:boundary_residual}, the steady residual $\br$ is nonzero only at $k=0$ and $N$. Since $\bR(\bz^\star)=0$, the deviation $\bz^\star-\bar\bz$ is, to first order, $-\Kt^{-1}\br$. Whether the fixed KKT point stays near the steady state in the interior therefore depends on how strongly $\Kt^{-1}$ transmits a perturbation at time $0$ or $N$ to an intermediate time $k$. Sec.~\ref{sec:kkt_structure} derives a~priori checkable conditions under which this transmission decays exponentially, uniformly in $N$, and Sec.~\ref{sec:turnpike} then turns this into a bound on the deviation of the nonlinear solution.

\section{Uniform Properties of the Steady-State KKT Matrix}
\label{sec:kkt_structure}
This section states the conditions on the steady-state block and the two boundary blocks under which the steady-state KKT matrix $\bar K$ is uniformly well-conditioned and the blocks of its inverse decay exponentially, independently of $N$. The conditions are in two parts. First, a matrix inequality guarantees uniform curvature of the Lagrangian along the linearized dynamics, even when the stage Lagrangian is nonconvex (Prop. \ref{prop:usosc}). Stabilizability of the linearized dynamics then gives a uniform lower bound on the smallest singular value of the constraint Jacobian (Prop. \ref{prop:ulicq}). Finally, Prop. \ref{prop:kkt_decay} combines both these parts with the block-tridiagonal structure of $\Kt$ to obtain exponential decay of $\Kt^{-1}$ away from its block diagonal.

\subsection{Curvature Along the Linearized Dynamics}
To guarantee that $\bar H$ is uniformly positive definite on $\ker\bar A$ without requiring the stage Lagrangian Hessian $\bar H_{\mathrm{ss}}$ itself to be positive definite, we impose a matrix inequality at the steady state, involving a symmetric \emph{storage matrix} $P$, together with conditions on the two boundary blocks.

\begin{assumption}[Steady-State Curvature Condition]
  \label{assum:dissipativity}
  There exist a symmetric matrix $P\in\R^{n\times n}$ and a constant $\nu>0$, independent of $N$, such that the following hold:
  \begin{itemize}
    \item[(i)] \emph{Interior steady-state block:}
    \begin{equation}
      \label{eq:SD}
      \widetilde H_{\mathrm{ss}}\coloneqq\bar H_{\mathrm{ss}}+\begin{bmatrix}P&0\\0&0\end{bmatrix}-\begin{bmatrix}\bar F^\top\\\bar G^\top\end{bmatrix}P\begin{bmatrix}\bar F&\bar G\end{bmatrix}\succeq\nu I_{n+m};
    \end{equation}
    \item[(ii)] \emph{Initial and terminal boundary blocks:}
    \begin{subequations}
    \label{eq:SD_boundary}
    \begin{align}
        \widetilde H_0&\coloneqq\bar H_0-G_0^\top P G_0\succeq\nu I_m,\\
      \widetilde H_N&\coloneqq\bar H_N+P\succeq0\qquad\forall N.
    \end{align}
    \end{subequations}
  \end{itemize}
\end{assumption}

Assumption~\ref{assum:dissipativity} is a local, matrix form of the strict dissipativity condition assumed in, e.g.,~\cite{angeli2012average,gruene2013economic,damm2014exponential,faulwasser2018economic,gruene2016relation} with the quadratic storage function $S(x)=-\bar\lambda^\top(x-\bar x)+\frac12(x-\bar x)^\top P(x-\bar x)$, where the linear term ensures $\nabla S(\bar x)=-\bar\lambda$, matching the rotated stage cost of Sec. \ref{sec:value}. We emphasize, though, that the matrix $\bar H_{\mathrm{ss}}$ need not be positive semidefinite. Indeed, adding the telescoping storage term $P-\bar F^\top P\bar F$ can make $\widetilde H_{\mathrm{ss}}$ positive definite even when the stage Lagrangian is nonconvex. We also note that, unlike trajectory-level dissipativity hypotheses,~\eqref{eq:SD}--\eqref{eq:SD_boundary} are linear matrix inequalities in $P$ and $\nu$ and can be verified a~priori, before solving~\eqref{prob:P}. The initial-block inequality in~\eqref{eq:SD_boundary} depends on $x_0$ through $\bar H_0$ and $G_0$ and can fail when $x_0$ is far from $\bar x$, even if the finite-horizon solution is well-conditioned. For input-affine dynamics with constant $D_uf$ and a stage cost that is separable in $x$ and $u$, $\bar H_0$ and $G_0$ do not depend on $x_0$. Sec.~\ref{sec:value} interprets $P$ through the Hessian of a $C^2$ value function at $\bar x$.

We start with the following result.
\begin{proposition}[Uniform Reduced-Hessian Positivity]
  \label{prop:usosc}
  Suppose that Assumptions~\ref{assum:regularity} and~\ref{assum:dissipativity} hold, and let
  \begin{equation}
    \label{eq:c_def}
    c\coloneqq\frac{\nu}{1+2M_f^2}.
  \end{equation}
  Then, for every $N\ge1$, $\delta\bw^\top\bar H\,\delta\bw\ge c\|\delta\bw\|^2$ for all $\delta\bw\in\ker\bar A$.
\end{proposition}
\begin{proof}
Let $\delta\bw\in\ker\bar A$, with blocks $\delta u_k$ and $\delta x_k$, and $\delta x_0=0$. By~\eqref{eq:A_blocks}, $\delta x_1=G_0\delta u_0$ and $\delta x_{k+1}=\bar F\delta x_k+\bar G\delta u_k$ for $1\le k\le N-1$. Since $\bar H$ is block diagonal, we can write
\begin{align}
\nonumber
    &\delta\bw^\top\bar H\,\delta\bw \\
    = \ &\delta u_0^\top\bar H_0\,\delta u_0+\sum_{k=1}^{N-1}\begin{bmatrix}\delta x_k\\\delta u_k\end{bmatrix}^\top\bar H_{\mathrm{ss}}\begin{bmatrix}\delta x_k\\\delta u_k\end{bmatrix} +\delta x_N^\top\bar H_N\,\delta x_N.
\end{align}
We add the telescoping sum $\sum_{k=1}^{N-1}(\delta x_k^\top P\delta x_k-\delta x_{k+1}^\top P\delta x_{k+1})+\delta x_N^\top P\delta x_N-\delta x_1^\top P\delta x_1=0$. Using $\delta x_1=G_0\delta u_0$ and $\delta x_{k+1}=[\bar F\ \bar G]\col(\delta x_k,\delta u_k)$, this yields

\begin{align}
\nonumber
    &\delta\bw^\top\bar H\,\delta\bw \\
\label{eq:usosc_telescope}
  = \ &\delta u_0^\top\widetilde H_0\,\delta u_0
  +\delta x_N^\top\widetilde H_N\,\delta x_N + \sum_{k=1}^{N-1}\begin{bmatrix}\delta x_k\\\delta u_k\end{bmatrix}^\top\widetilde H_{\mathrm{ss}}\begin{bmatrix}\delta x_k\\\delta u_k\end{bmatrix}\\
  &\ge\nu\Bigl(\|\delta u_0\|^2+\sum_{k=1}^{N-1}\bigl(\|\delta x_k\|^2+\|\delta u_k\|^2\bigr)\Bigr),
\end{align}
where the inequality follows from~\eqref{eq:SD}--\eqref{eq:SD_boundary}. The right-hand side contains every block of $\delta\bw$ except $\delta x_N$. By~\eqref{eq:A_blocks_k}, $\delta x_N=\bar F\delta x_{N-1}+\bar G\delta u_{N-1}$ (or $\delta x_1=G_0\delta u_0$ when $N=1$), so $\|\delta x_N\|^2\le2M_f^2(\|\delta x_{N-1}\|^2+\|\delta u_{N-1}\|^2)$. Hence $\|\delta\bw\|^2\le(1+2M_f^2)\bigl(\|\delta u_0\|^2+\sum_{k=1}^{N-1}(\|\delta x_k\|^2+\|\delta u_k\|^2)\bigr)$, and the claim follows from~\eqref{eq:usosc_telescope}.
\end{proof}

\subsection{Regularity of the Constraints}
Since the linearized dynamics in $\bar A$ are time invariant at every interior stage $k\ge1$, uniform constraint regularity needs only stabilizability of the linearization at the steady state. We make the following assumption.
\begin{assumption}[Steady-State Stabilizability]
  \label{assum:controllability}
  The linearized pair $(\bar F,\bar G)$ at the steady state is stabilizable.
\end{assumption}

We note that this stabilizability assumption is weaker than the controllability assumed in optimality-condition analyses in the literature~\cite{porretta2013long,trelat2015turnpike}. Further, it cannot be weakened in general to obtain horizon-independent bounds. Finally, we emphasize that we do not impose any condition on the initial-stage matrix $G_0=D_uf(x_0,\bar u)$.

The following result now follows.
\begin{proposition}[Uniform Constraint Qualification]
  \label{prop:ulicq}
  Suppose that Assumptions~\ref{assum:regularity} and~\ref{assum:controllability} hold. Let $\Gamma\in\R^{m\times n}$ be a gain such that $\bar F+\bar G\Gamma$ is Schur stable.
  Let $C_\Gamma\ge1$ and $r\in(0,1)$ satisfy $\|(\bar F+\bar G\Gamma)^i\|\le C_\Gamma r^i$ for all $i\ge0$, and 
  \begin{equation}
    \label{eq:gamma_def}
    \gamma\coloneqq\frac{1-r}{C_\Gamma(1+\|\Gamma\|)}.
  \end{equation}
  Then, for every $N\ge1$, $\bar A\bar A^\top\succeq\gamma^2 I_{Nn}$ and $\sigma_{\min}(\bar A)\ge\gamma$.
\end{proposition}

The proof is provided in Apps. \ref{app:prop_ulicq}. It relies on the construction of a right inverse of $\bar A$ of norm at most $1/\gamma$. For a given $b=\col(b_0,\dots,b_{N-1})$, we find $\delta\bw$ with $\bar A\,\delta\bw=b$. To do so, we set the initial input to zero, which fixes $\delta x_1=-b_0$, and the later inputs use the stabilizing feedback $\delta u_k=\Gamma\delta x_k$. This ensures that the response to the residuals $b_j$ is a convolution with the decaying sequence $(\bar F+\bar G\Gamma)^i$.

\subsection{Exponential Decay of the Inverse KKT Matrix}
Propositions \ref{prop:usosc} and \ref{prop:ulicq} bound the singular values of $\bar K$ from both sides. With $c$ and $\gamma$ from~\eqref{eq:c_def} and~\eqref{eq:gamma_def}, define
\begin{subequations}
  \label{eq:cond_constants}
  \begin{align}
  \overline\sigma&\coloneqq\max\bigl\{\|\bar H_0\|,\|\bar H_{\mathrm{ss}}\|,M_\phi\bigr\}+2M_f+1, \label{eq:sigma_bar}\\
  \underline\sigma&\coloneqq\Lambda^{-1}, \label{eq:sigma_under}\\
  \Lambda&\coloneqq\frac{(1+\overline\sigma/\gamma)^2}{c}+\frac{2+\overline\sigma/\gamma}{\gamma}, \label{eq:Lambda_def}
  \end{align}
\end{subequations}
and 
\begin{subequations}
  \label{eq:decay_constants}
  \begin{align}
  \rho&\coloneqq\Bigl(\frac{\overline\sigma-\underline\sigma}{\overline\sigma+\underline\sigma}\Bigr)^{1/2}, \label{eq:rho_def}\\
  C&\coloneqq\frac{3\overline\sigma C_M}{\rho}, \label{eq:C_def}\\
  C_M&\coloneqq\max\Bigl\{\frac{1}{\underline\sigma^2},\frac{(\underline\sigma+\overline\sigma)^2}{2\underline\sigma^2\overline\sigma^2}\Bigr\}. \label{eq:CM_def}
  \end{align}
\end{subequations}

Note that $\overline\sigma\ge1$ and $\gamma\le1-r<1$, and, since $\ker\bar A\ne\{0\}$, $c\le\|\bar H\|<\overline\sigma$ by Prop. \ref{prop:usosc}. Hence $\Lambda>(\overline\sigma/\gamma)^2/c>\overline\sigma/\gamma^2$, so $\underline\sigma<\gamma^2/\overline\sigma<\overline\sigma$ and $\rho\in(0,1)$.

Since $\Pi$ is a permutation, $\Kt$ and $\bar K$ have the same singular values, so the bounds of Lemma~\ref{lem:cond} apply to $\Kt$. Bounds on the singular values alone show that $\Kt^{-1}$ is bounded, but not that its blocks $[\Kt^{-1}]_{ij}$ decay with the distance $|i-j|$ between time indices. Instead, we prove the required decay property from the symmetric block-tridiagonal structure of $\Kt=D\bR(\bar\bz)$ (App.~\ref{app:prop_kkt_decay}, Lemma~\ref{lem:banded}). Applying Chebyshev polynomial approximation for banded matrices~\cite{demko1984decay} yields exponential decay of the inverse blocks through the following result proved in App.~\ref{app:prop_kkt_decay}.
\begin{proposition}[Conditioning-Based KKT Decay]
  \label{prop:kkt_decay}
  Suppose that Assumptions~\ref{assum:regularity}--\ref{assum:controllability} hold, and let $N\ge1$. Then $\underline\sigma\le\sigma_{\min}(\bar K)\le\|\bar K\|\le\overline\sigma$, the matrices $\bar K$ and $\Kt=\Pi\bar K\Pi^\top$ are invertible, and
  \begin{equation}
    \label{eq:kkt_decay}
    \bigl\|[\Kt^{-1}]_{ij}\bigr\|\le C\rho^{|i-j|},\qquad 0\le i,j\le N,
  \end{equation}
  where $\underline\sigma,\overline\sigma,C,\rho$ are the explicit constants in~\eqref{eq:cond_constants}--\eqref{eq:decay_constants}.
\end{proposition}

\section{Exponential Turnpike Theorem}
\label{sec:turnpike}
We now combine the boundary-localized residual (Lemma~\ref{lem:boundary_residual}) with the exponential decay of the inverse KKT matrix (Prop. \ref{prop:kkt_decay}) to bound the deviation of a KKT point from the repeated steady state. The nonlinearity enters through a remainder that is small when the Jacobian of the KKT residual is Lipschitz near the steady state and the KKT point is close to it. Thm. \ref{thm:turnpike} provides the estimate for such a point and Thm. \ref{thm:existence} then shows that one exists when the boundary residuals are small.

\begin{assumption}[Local Lipschitz Continuity]
  \label{assum:lipschitz}
  There exist constants $\bar\delta>0$ and $L_R\ge0$, independent of $N$, such that for all $N\ge1$, each $k=0,\dots,N$, and all $\bz,\bz'\in\Tube_{\bar\delta}$,
  \begin{equation}
    \label{eq:lipschitz}
    \|DR_k(\bz)-DR_k(\bz')\|\le L_R\sum_{j\in\Nb(k)}\|z_j-z_j'\|,
  \end{equation}
  where $\Nb(\cdot)$ is as defined in Remark \ref{remark:nb}.
\end{assumption}

Let $\tilde\rho\in(\rho,1)$ be the decay rate of the turnpike estimate below. Let $C$ be the constant in~\eqref{eq:decay_constants}. Define
\begin{align}
  \label{eq:Cgamma}
  C_\gamma &\coloneqq \frac{1}{1-\rho/\tilde\rho}+\frac{\rho\tilde\rho}{1-\rho\tilde\rho}, \\
  C_Q &\coloneqq \frac{\sqrt3}{2}L_R, \\
  \label{eq:delta0}
  \delta_0 &\coloneqq  \begin{cases}
      \min\Bigl\{\bar\delta,\ \frac{\tilde\rho}{6CC_QC_\gamma}\Bigr\}, &L_R > 0, \\
      \bar \delta, &L_R = 0.
  \end{cases}
\end{align}

\begin{assumption}[Proximity]
  \label{assum:proximity}
  For some $\tilde\rho\in(\rho,1)$ and some $\delta\in(0,\delta_0]$, with $\delta_0$ from~\eqref{eq:delta0}, the fixed KKT point satisfies $\bz^\star\in\Tube_\delta$, that is, $\max_{0\le k\le N}\|z_k^\star-\bar z_k\|\le\delta$.
\end{assumption}

Assumption~\ref{assum:proximity} requires the fixed KKT point to lie within a distance $\delta$ of the repeated steady state. We emphasize that it does not presuppose any decay. Instead, Thm. \ref{thm:turnpike} shows that, under this assumption, the deviation is, in fact, exponentially small away from both ends. We note that the assumption makes the result local. This is a general feature of turnpike theorems obtained by linearizing the optimality system about the steady state, which require the boundary data to be close to the steady state~\cite{trelat2015turnpike,gruene2021abstract}. The threshold $\delta_0$ decreases as $\tilde\rho$ approaches $\rho$, so a faster certified decay rate requires a smaller radius (Prop. \ref{prop:conditioning}). 

We now state the asymmetric exponential turnpike theorem below.
\begin{theorem}[Asymmetric Exponential Turnpike]
  \label{thm:turnpike}
  Suppose that Assumptions~\ref{assum:regularity}--\ref{assum:controllability} hold, with $C$ and $\rho$ defined in~\eqref{eq:decay_constants}. Consider a constant $\tilde\rho\in(\rho,1)$ such that Assumptions~\ref{assum:lipschitz} and~\ref{assum:proximity} hold for this rate. Then, for every $N\ge1$, the deviation $h_k\coloneqq z_k^\star-\bar z_k$ of the fixed KKT point from the repeated steady sequence satisfies
  \begin{equation}
    \label{eq:turnpike}    \|h_k\|\le2C\bigl(\|r_0\|\,\tilde\rho^{\,k}+\|r_N\|\,\tilde\rho^{\,N-k}\bigr),\quad k=0,\dots,N,
  \end{equation}
  where $r_0,r_N$ are the boundary residuals defined in~\eqref{eq:boundary_residuals}. In particular, with $C_0\coloneqq2C\|r_0\|$ and $C_N\coloneqq2C\|r_N\|$,
  \begin{equation}
    \label{eq:turnpike_xu}
    \left\|\begin{bmatrix}x_k^\star-\bar x\\u_k^\star-\bar u\end{bmatrix}\right\|\le C_0\tilde\rho^{\,k}+C_N\tilde\rho^{\,N-k},\quad k=1,\dots,N-1.
  \end{equation}
\end{theorem}

The proof relies on two preliminary results whose proofs are provided in Appendix~\ref{app:turnpike_lemmas}. The first bounds the remainder of the linearization of $\bR$ at the repeated steady sequence.
\begin{lemma}[Linearization Error]
  \label{lem:remainder}
  Suppose that Assumption~\ref{assum:lipschitz} holds and that $\bz^\star\in\Tube_\delta$ for some $\delta\in(0,\bar\delta]$. Define $\bh\coloneqq\bz^\star-\bar\bz$, with blocks $h_k$, and let $\mathcal Q(\bh)\coloneqq\int_0^1[D\bR(\bar\bz+\theta\bh)-\Kt]\bh\,d\theta$, with blocks $\mathcal Q_k(\bh)$. Then, for $k=0,\dots,N$,
  \begin{equation}
    \label{eq:remainder}
    \|\mathcal Q_k(\bh)\|\le C_Q\sum_{j\in\Nb(k)}\|h_j\|^2\le C_Q\delta\sum_{j\in\Nb(k)}\|h_j\|.
  \end{equation}
\end{lemma}
The second bounds the convolution of the decaying inverse blocks with a profile that has two exponential tails.
\begin{lemma}[Convolution of Exponential Profiles]
  \label{lem:conv}
  Let $0<\rho<\tilde\rho<1$, $a,b\ge0$, and $W_k\coloneqq a\tilde\rho^{\,k}+b\tilde\rho^{\,N-k}$ for $k=0,\dots,N$. Then
  \begin{align}
      \sum_{j=0}^N\rho^{|k-j|}W_j\le C_\gamma W_k,\qquad k=0,\dots,N,
  \end{align}
  and $W_j\le\tilde\rho^{-1}W_k$ whenever $|j-k|\le1$.
\end{lemma}

\begin{proof} (Proof of Thm. \ref{thm:turnpike})
{Let $\bh\coloneqq\bz^\star-\bar\bz$. By Prop. \ref{prop:kkt_decay}, $\Kt=D\bR(\bar\bz)$ is invertible and satisfies~\eqref{eq:kkt_decay}. Since $\bR(\bz^\star)=0$ and $\bR(\bar\bz)=\br$, integrating $D\bR$ along the segment $\theta\mapsto\bar\bz+\theta\bh$, $\theta\in[0,1]$, yields
\begin{align}
    0=\bR(\bz^\star)=\br+\Kt\bh+\mathcal Q(\bh),
\end{align}
where $\mathcal Q(\bh)\coloneqq\int_0^1[D\bR(\bar\bz+\theta\bh)-\Kt]\bh\,d\theta$.
Hence
\begin{equation}
  \label{eq:fixed_point}
  \bh=-\Kt^{-1}\br-\Kt^{-1}\mathcal Q(\bh).
\end{equation}}
By Lemma \ref{lem:boundary_residual}, only $r_0$ and $r_N$ are nonzero. Thus, $[\Kt^{-1}\br]_k=[\Kt^{-1}]_{k0}r_0+[\Kt^{-1}]_{kN}r_N$. By \eqref{eq:kkt_decay},
\begin{equation}
  \label{eq:linear_response}
  \bigl\|[\Kt^{-1}\br]_k\bigr\|\le C\bigl(\|r_0\|\rho^k+\|r_N\|\rho^{N-k}\bigr),\quad0\le k\le N.
\end{equation}
Since $\delta\le\delta_0\le\bar\delta$, Lemma \ref{lem:remainder} yields $\|\mathcal Q_k(\bh)\|\le C_Q\delta\sum_{j\in\Nb(k)}\|h_j\|$ for the blocks $\mathcal Q_k$ of $\mathcal Q$.

To compare the total deviation against a two-tailed profile, fix $\vartheta>0$ and define
\begin{subequations}
\begin{align}
    W_k&\coloneqq(\|r_0\|+\vartheta)\tilde\rho^{\,k}+(\|r_N\|+\vartheta)\tilde\rho^{\,N-k}>0,\\
  M&\coloneqq\max_{0\le k\le N}\|h_k\|/W_k.
\end{align}
\end{subequations}
By Lemma \ref{lem:conv}, $W_l\le\tilde\rho^{-1}W_j$ for $l\in\Nb(j)$ and $\sum_j\rho^{|k-j|}W_j\le C_\gamma W_k$. Hence, we have that $\|\mathcal Q_j(\bh)\|\le C_Q\delta M\sum_{l\in\Nb(j)}W_l\le3C_Q\delta\tilde\rho^{-1}MW_j$. Thus, \eqref{eq:kkt_decay} yields
\[
  \begin{aligned}
  \bigl\|[\Kt^{-1}\mathcal Q(\bh)]_k\bigr\|&\le C\sum_{j=0}^N\rho^{|k-j|}\|\mathcal Q_j(\bh)\|\\
  &\le\frac{3CC_QC_\gamma}{\tilde\rho}\delta MW_k\le\tfrac12MW_k,
  \end{aligned}
\]
where the last step uses the fact that $\delta\le\delta_0$. Since $\rho<\tilde\rho$, from~\eqref{eq:linear_response}, we can conclude that $\|[\Kt^{-1}\br]_k\|\le CW_k$. Inserting the two bounds into~\eqref{eq:fixed_point} gives $\|h_k\|\le CW_k+\tfrac12MW_k$ for every $k$. Dividing by $W_k$ and taking the maximum over $k$ yields $M\le C+\tfrac12M$, and hence $M\le2C$, since $M$ is finite. In other words, we have $\|h_k\|\le2CW_k$ for every $\vartheta>0$. Letting $\vartheta\to0$ gives~\eqref{eq:turnpike}. Finally, for $1\le k\le N-1$, the vector $\col(x_k^\star-\bar x,u_k^\star-\bar u)$ is a subvector of $h_k$, so its norm is at most $\|h_k\|$, which gives~\eqref{eq:turnpike_xu}.
\end{proof}
\begin{remark}
The right-hand side of~\eqref{eq:turnpike} consists of two exponential tails. The first is generated by the initial residual and decays with the distance $k$ from the initial time. The second is generated by the terminal residual and decays with the distance $N-k$ from the final time. Since $z_k$ also contains the multiplier $\lambda_{k+1}$, \eqref{eq:turnpike} also bounds the deviation of the multipliers from $\bar\lambda$. We note also that both amplitudes are bounded independently of $N$. The residual $r_0$ depends only on $x_0$ and the steady state. For the residual $r_N$, the terminal KKT condition gives $\nabla\phi_N(x_N^\star)=\lambda_N^\star$, and Assumption~\ref{assum:proximity} gives $\|x_N^\star-\bar x\|,\|\lambda_N^\star-\bar\lambda\|\le\delta$. Finally, on the segment between $\bar x$ and $x_N^\star$, Assumptions~\ref{assum:regularity} and~\ref{assum:lipschitz} guarantee that $\|\nabla^2\phi_N\|\le M_\phi+L_R\delta$. The mean value theorem then yields
\begin{align}
\label{eq:rN_bound}
    \|r_N\|&\le\|\nabla\phi_N(\bar x)-\nabla\phi_N(x_N^\star)\|+\|\lambda_N^\star-\bar\lambda\| \\
\nonumber
  &\le(1+M_\phi+L_R\delta)\delta.
\end{align}
Replacing both amplitudes by $\max\{C_0,C_N\}$ recovers the familiar symmetric estimate $\tilde C(\tilde\rho^{\,k}+\tilde\rho^{\,N-k})$ from the literature~\cite{damm2014exponential,trelat2015turnpike}. Keeping them separate provides additional insight. It shows, for instance, that the approach phase disappears when $r_0=0$. Sec.~\ref{sec:arcs} turns such observations into quantitative statements.
\end{remark}

For linear--quadratic problems, $\bR$ is affine, so the linearization remainder $\mathcal Q(\bh)$ in~\eqref{eq:fixed_point} vanishes, and neither Assumption~\ref{assum:lipschitz} nor Assumption~\ref{assum:proximity} is needed. The two-tail estimate then holds at the rate $\rho$ itself, for all boundary data. This has the form of the classical linear--quadratic turnpike estimate~\cite{wilde1972dichotomy,anderson1987optimal,trelat2015turnpike}, with a certified bound on the decay rate in place of the sharp rate given by the Riccati equation, as stated in the following result.
\begin{corollary}[Linear-Quadratic Problems]
  \label{cor:lq}
  Suppose that $f$ is affine, that $\ell$ and $\phi_N$ are quadratic, and that $\nabla^2\phi_N$ does not depend on $N$. Suppose that Assumptions~\ref{assum:dissipativity} and~\ref{assum:controllability} hold, and let $N\ge1$ with $C$ and $\rho$ defined in~\eqref{eq:decay_constants}. Then, the deviation $\bh\coloneqq\bz^\star-\bar\bz$, with blocks $h_k$, satisfies $\bh=-\Kt^{-1}\br$ and
  \begin{equation}
    \label{eq:turnpike_lq}
    \|h_k\|\le C\bigl(\|r_0\|\,\rho^{k}+\|r_N\|\,\rho^{N-k}\bigr),\qquad k=0,\dots,N.
  \end{equation}
\end{corollary}
\begin{proof}
In this case, Assumption~\ref{assum:regularity} holds automatically, with $M_\phi=\|\nabla^2\phi_N\|$. Since $f$ is affine and $\ell$ and $\phi_N$ are quadratic, $\bR$ is affine with constant Jacobian $D\bR=\Kt$. Hence $0=\bR(\bz^\star)=\bR(\bar\bz)+\Kt(\bz^\star-\bar\bz)=\br+\Kt\bh$, that is, $\bh=-\Kt^{-1}\br$. By Prop. \ref{prop:kkt_decay}, $\Kt$ is invertible and $\bz^\star$ is the only KKT point. By Lemma~\ref{lem:boundary_residual}, only $r_0$ and $r_N$ are nonzero, so $h_k=-[\Kt^{-1}]_{k0}r_0-[\Kt^{-1}]_{kN}r_N$. Thus,~\eqref{eq:kkt_decay} yields~\eqref{eq:turnpike_lq}.
\end{proof}
In the nonlinear case, the linearization error makes the guarantee of Thm. \ref{thm:turnpike} weaker than that of Cor. \ref{cor:lq} in three ways. Specifically, the decay rate is the slower $\tilde\rho$, the amplitude is $2C$ in place of $C$, and the proximity of the KKT point to the steady state must be assumed rather than automatically guaranteed.
Instead of assuming proximity, we show in the following result that, if the two boundary residuals are small enough, a KKT point near the steady state exists. The advantage of this approach is that the smallness condition can be \emph{checked} before solving~\eqref{prob:P}, although it may be restrictive.
\begin{theorem}[Existence and Local Optimality]
  \label{thm:existence}
  Suppose that Assumptions~\ref{assum:regularity}--\ref{assum:lipschitz} hold, with $C$ and $\rho$ defined in~\eqref{eq:decay_constants}. Let $\tilde\rho\in(\rho,1)$, $N\ge1$, $C_\gamma$ as in~\eqref{eq:Cgamma}, $s\coloneqq\|r_0\|+\|r_N\|$, and $W_k\coloneqq\|r_0\|\tilde\rho^{\,k}+\|r_N\|\tilde\rho^{\,N-k}$. Define
  \begin{equation}
    \label{eq:eps0}
    s_0\coloneqq\min\left\{\frac{\bar\delta}{2C},\ \frac{\tilde\rho}{36\,C^2C_\gamma L_R}\right\},
  \end{equation}
  with $s_0\coloneqq\bar\delta/(2C)$ if $L_R=0.$
  If $0<s\le s_0$, then the following hold:
  \begin{enumerate}[label=(\roman*)]
    \item Problem~\eqref{prob:P} has a KKT point $\bz^\star$ whose deviation $h_k=z_k^\star-\bar z_k$ satisfies~\eqref{eq:turnpike}--\eqref{eq:turnpike_xu}.
    \item $\bz^\star$ is the only KKT point $\bz$ of~\eqref{prob:P} with $\|z_k-\bar z_k\|\le2CW_k$ for all $k$. Moreover, every KKT point in $\Tube_\delta$ with $\delta\le\delta_0$ from~\eqref{eq:delta0} equals $\bz^\star$.
    \item If, in addition, $6\sqrt3\,C L_R\,s<(1-\rho)/(C(1+\rho))$, then the primal part $\bw^\star$ of $\bz^\star$ is a strict local minimizer of~\eqref{prob:P}.
  \end{enumerate}
\end{theorem}
Thm. \ref{thm:existence} is proved in Appendix~\ref{app:thm_existence}. It assumes that $s=\|r_0\|+\|r_N\|>0$ because the case $s=0$ is trivial. Indeed, if both residuals vanish (for example, when $x_0=\bar x$ and $\nabla\phi_N(\bar x)=\bar\lambda$), then the repeated steady sequence $\bar\bz$ is itself a KKT point, and by Thm. \ref{thm:turnpike}, it is the only KKT point in $\Tube_{\delta_0}$. For $0<s\le s_0$, the theorem shows that a KKT point satisfying the proximity assumption of Thm. \ref{thm:turnpike} exists, so that assumption holds automatically. For $s>s_0$, the theorem provides no existence claim, but Thm. \ref{thm:turnpike} still applies to any computed KKT point in $\Tube_{\delta_0}$.

\section{Quantitative Geometry of the Turnpike Phases}
\label{sec:arcs}
Theorems~\ref{thm:turnpike} and~\ref{thm:existence} bound the deviation of the KKT point from the steady state at each time by two exponential tails. However, we still do not have a quantitative answer to questions such as how many steps are spent approaching and leaving the turnpike, when one phase is longer than the other, and how long the horizon must be for a plateau to exist. In this section, we convert this bound into quantitative statements about the three phases of the trajectory. We fix a tolerance $\varepsilon>0$ and say that the trajectory is at the turnpike at time $k$ if $\|h_k\|\le\varepsilon$, where $h_k$ is the deviation of the stage vector $z_k$. 

Further, let $\tilde\rho$ be the decay rate in Thm. \ref{thm:turnpike} or~\ref{thm:existence}, and let
\begin{equation}
  \label{eq:arc_notation}
  \Theta\coloneqq\frac{1}{\ln(1/\tilde\rho)}.
\end{equation}
For $s>0$, let $\ln_+s\coloneqq\max\{\ln s,0\}$, and set $\ln_+0\coloneqq0$. The \emph{decay length} $\Theta$ is the number of time steps over which $\tilde\rho^{\,k}$ decreases by the factor $e$. 
For $\varepsilon>0$, define the {approach} and {departure widths} as
\begin{equation}
  \label{eq:arc_widths}
  \tau_0(\varepsilon)\coloneqq\Theta\,\ln_+\!\frac{4C\|r_0\|}{\varepsilon},
  \qquad
  \tau_N(\varepsilon)\coloneqq\Theta\,\ln_+\!\frac{4C\|r_N\|}{\varepsilon}.
\end{equation}
Finally, let $T_0\coloneqq\lceil\tau_0(\varepsilon)\rceil$ and $T_N\coloneqq\lceil\tau_N(\varepsilon)\rceil$.

We have the following result.
\begin{theorem}
  \label{thm:arc_law}
  Let $N\ge1$, $\varepsilon>0$, and let $\bz^\star$ satisfy the estimate~\eqref{eq:turnpike}, as guaranteed by Thm. \ref{thm:turnpike} or~\ref{thm:existence}. Then the following hold.
  \begin{enumerate}[label=(\roman*)]
    \item Every time at which the trajectory is farther than $\varepsilon$ from the turnpike lies in one of two end windows:
    \[
      \{k:\|h_k\|>\varepsilon\}\subseteq\{0,\dots,T_0-1\}\cup\{N-T_N+1,\dots,N\}.
    \]
    In particular, the trajectory is farther than $\varepsilon$ from the turnpike for at most $T_0+T_N\le\tau_0(\varepsilon)+\tau_N(\varepsilon)+2$ time steps, and $\|h_k\|\le\varepsilon$ for every $k$ with $T_0\le k\le N-T_N$.
    \item If $\|r_0\|$ and $\|r_N\|$ both exceed $\varepsilon/(4C)$, then
    \begin{align}
        \tau_N(\varepsilon)-\tau_0(\varepsilon)=\Theta\ln\frac{\|r_N\|}{\|r_0\|}.
    \end{align}
    
    \item If $N\ge T_0+T_N$, the set of times at the turnpike is nonempty. If both residuals exceed $\varepsilon/(4C)$, then $\tau_0(\varepsilon)+\tau_N(\varepsilon)=N_\star(\varepsilon)$, where
    \begin{align}
        N_\star(\varepsilon)\coloneqq2\Theta\ln\frac{4C\sqrt{\|r_0\|\|r_N\|}}{\varepsilon}.
    \end{align}
  \end{enumerate}
\end{theorem}
\begin{proof}
  \begin{enumerate}[label=(\roman*)]
\item Suppose $\|h_k\|>\varepsilon$. By~\eqref{eq:turnpike}, $2C\big(\|r_0\|\tilde\rho^{\,k}+\|r_N\|\tilde\rho^{\,N-k}\big)>\varepsilon$, so at least one of the two terms exceeds $\varepsilon/(4C)$. If $\|r_0\|\tilde\rho^{\,k}>\varepsilon/(4C)$, then $k<\Theta\ln\big(4C\|r_0\|/\varepsilon\big)\le\tau_0(\varepsilon)$ or $k\le T_0-1$. Similarly, if $\|r_N\|\tilde\rho^{\,N-k}>\varepsilon/(4C)$, then $N-k<\tau_N(\varepsilon)$, which implies $k\ge N-T_N+1$. The count follows from $T_0+T_N\le\tau_0+\tau_N+2$.
 \item If both residuals exceed $\varepsilon/(4C)$, both logarithms in~\eqref{eq:arc_widths} are positive, so $\ln_+$ can be replaced by $\ln$. A simple subtraction yields the identity.
\item If $N\ge T_0+T_N$, then $k=T_0$ satisfies $T_0\le k\le N-T_N$ and $\|h_{T_0}\|\le\varepsilon$ by (i). If both residuals exceed $\varepsilon/(4C)$, adding the two widths yields $\tau_0+\tau_N=\Theta\big(\ln\frac{4C\|r_0\|}{\varepsilon}+\ln\frac{4C\|r_N\|}{\varepsilon}\big)=N_\star(\varepsilon)$.
\end{enumerate}
\end{proof}
The theorem splits the trajectory into an approach phase, a plateau, and a departure phase. The two end phases last at most $\Theta$ times a logarithm of the corresponding residual over the tolerance. Thus, they grow at most logarithmically in the residual and in $1/\varepsilon$, and the phase with the larger residual has the larger bound. We note that the horizon does not affect these bounds and only determines how long the plateau is. A phase disappears when its residual vanishes. In particular, if $x_0=\bar x$, then $r_0=0$ and $T_0=0$ and there is no approach phase. Similarly, if $\nabla\phi_N(\bar x)=\bar\lambda$, then $r_N=0$ and $T_N=0$ and there is no departure phase. If both residuals vanish, \eqref{eq:turnpike} implies that $\bz^\star=\bar\bz$. The condition $\nabla\phi_N(\bar x)=\bar\lambda$ can be met by the choice of the terminal penalty, for example, $\phi_N(x)=\bar\lambda^\top x+\tfrac12(x-\bar x)^\top P_f(x-\bar x)$ with $P_f+P\succeq0$ (which also satisfies the terminal curvature condition $\widetilde H_N\succeq0$ in~\eqref{eq:SD_boundary}). Linear end penalties of this kind are known to guarantee asymptotic stability in economic MPC without terminal constraints~\cite{zanon2018economic}. 

Item~(i) also provides the common qualitative form of the turnpike property, namely that, for every $\varepsilon>0$, the number of times at which the trajectory lies outside an $\varepsilon$-neighborhood of the steady state is bounded independently of $N$~\cite{gruene2013economic,gruene2016relation,faulwasser2022turnpike}. Here, this number is at most $T_0+T_N\le\tau_0(\varepsilon)+\tau_N(\varepsilon)+2$ and the exceedances are confined to the two end windows. When both residuals exceed $\varepsilon/(4C)$ and $\varepsilon\ge4C\sqrt{\|r_0\|\|r_N\|}\,\tilde\rho^{\,(N-1)/2}$, we have $N\ge N_\star(\varepsilon)+1$, which gives $T_0+T_N\le N$. Thus item~(iii) certifies a nonempty plateau at a tolerance that decreases exponentially in $N$.

The phase bounds of Thm. \ref{thm:arc_law} scale with the decay length $\Theta$, which is set by the decay rate $\tilde\rho$. This rate may be chosen anywhere in $(\rho,1)$. Choosing it close to $\rho$ makes $\Theta$ small. However, $\rho$ itself is limited by the conditioning of the KKT matrix, and the admissible radius $\delta_0$ shrinks as $\tilde\rho$ approaches $\rho$. The next result quantifies both effects.

\begin{proposition}
  \label{prop:conditioning}
  Suppose that the hypotheses of Thm. \ref{thm:turnpike} hold. Let $\kappa\coloneqq\overline\sigma/\underline\sigma>1$, with $\overline\sigma,\underline\sigma$ from~\eqref{eq:cond_constants}. Then the following hold.
  \begin{itemize}
    \item[(i)] $\rho^2=(\kappa-1)/(\kappa+1)$, and the decay length $\Theta=1/\ln(1/\tilde\rho)$ satisfies
    \begin{equation}
      \label{eq:kappa_law}
      \kappa-\frac1\kappa\le\inf_{\tilde\rho\in(\rho,1)}\Theta=\frac{1}{\ln(1/\rho)}\le\kappa.
    \end{equation}
    \item[(ii)] If $L_R>0$, then the radius $\delta$ and the rate $\tilde\rho$ of Assumption~\ref{assum:proximity} satisfy
    \begin{equation}
      \label{eq:rate_radius}
      \tilde\rho\ge\rho+6CC_Q\delta \text{ and }\Theta\ge\frac{1}{\ln\bigl(1/(\rho+6CC_Q\delta)\bigr)}.
    \end{equation}
  \end{itemize}
\end{proposition}

\begin{proof}
(i) Dividing the numerator and the denominator of $\rho^2$ by $\underline\sigma$ yields $\rho^2=(\kappa-1)/(\kappa+1)$. The infimum of the decay length $\Theta=1/\ln(1/\tilde\rho)$ equals $1/\ln(1/\rho)$. The proof now follows by noting that $1/\kappa\le \ln(1/\rho) \le \kappa/(\kappa^2-1).$ 

(ii) By~\eqref{eq:delta0}, $\delta\le\tilde\rho/(6CC_QC_\gamma)$. Dropping the second term of $C_\gamma$ gives $C_\gamma\ge\tilde\rho/(\tilde\rho-\rho)$. Thus, $\delta\le(\tilde\rho-\rho)/(6CC_Q)$, which gives~\eqref{eq:rate_radius}.
\end{proof}

Prop. \ref{prop:conditioning} links the phase lengths to the conditioning of the steady-state KKT matrix. By part~(i), for rates $\tilde\rho$ close to $\rho$, the widths~\eqref{eq:arc_widths} are of the order $\kappa\ln(4C\|r_0\|/\varepsilon)$ and $\kappa\ln(4C\|r_N\|/\varepsilon)$, and no admissible rate does better. Each tightening of the tolerance by the factor $e$ therefore costs roughly $\kappa$ additional steps at each end. By~\eqref{eq:cond_constants}, $\kappa$ is large when the curvature margin $c$ or the stabilizability margin $\gamma$ is small, so the phases are long when either margin is small. Part~(ii) shows that $\tilde\rho$ can approach $\rho$ only if the proximity radius $\delta$ shrinks. A choice such as $\tilde\rho=(1+\rho)/2$ keeps both $\Theta$ and the radius within constant factors of their extremes.

\section{Value-Function Interpretation of the Storage}
\label{sec:value}
Assumption~\ref{assum:dissipativity} requires a storage matrix $P$. A natural way to obtain one is from the infinite-horizon value function. We may choose any storage function $S:\R^n\to\R$ that is twice continuously differentiable near $\bar x$ and satisfies $\nabla S(\bar x)=-\bar\lambda$, and use it to define the \emph{rotated stage cost}~\cite{angeli2012average,faulwasser2018economic}
\begin{equation}
  \label{eq:rotated_cost}
  \bar\ell(x,u)\coloneqq\ell(x,u)-\ell(\bar x,\bar u)+S(x)-S\bigl(f(x,u)\bigr).
\end{equation}
A direct computation, using $\nabla S(\bar x)=-\bar\lambda$ and the steady-state conditions~\eqref{eq:steady_kkt}, shows that $\nabla\bar\ell(\bar x,\bar u)=0$ and that the Hessian of $\bar\ell$ at the steady state is the left-hand side of~\eqref{eq:SD} with $P=\nabla^2S(\bar x)$. Hence,~\eqref{eq:SD} holds for some $\nu>0$ if and only if this Hessian is positive definite.

As an instance, we can choose $S=-V_\infty$, where $V_\infty$ is the shifted infinite-horizon value function
\begin{equation}
  \label{eq:value_fn}
  V_\infty(x)\coloneqq\inf_{\{u_k\}_{k\ge0}}\sum_{k=0}^\infty\bigl[\ell(x_k,u_k)-\ell(\bar x,\bar u)\bigr],
\end{equation}
subject to~\eqref{eq:dynamics} with $x_0=x$. The rotated cost then becomes the \emph{advantage function}
\begin{align}
    \mathcal A(x,u)\coloneqq\ell(x,u)-\ell(\bar x,\bar u)+V_\infty\bigl(f(x,u)\bigr)-V_\infty(x) \ge 0,
\end{align}
which is nonnegative by the Bellman equation. However, $\mathcal A$ vanishes along the graph of the optimal feedback $u=\pi_\infty(x)$. Thus, its Hessian at $(\bar x,\bar u)$ has rank at most $m<n+m$, and it cannot satisfy~\eqref{eq:SD} with $\nu>0$. Adding an arbitrarily small quadratic Lyapunov term for the closed-loop linearization repairs this rank deficiency, as the next proposition, proved in Appendix~\ref{app:prop_value}, shows.

\begin{proposition}
  \label{prop:value_storage}
  Suppose that Assumption~\ref{assum:regularity} holds. Further, assume that $V_\infty$ is twice continuously differentiable near $\bar x$ and solves the Bellman equation $V_\infty(x)=\inf_u\{\ell(x,u)-\ell(\bar x,\bar u)+V_\infty(f(x,u))\}$ with a $C^1$ optimal feedback $\pi_\infty$ satisfying $\pi_\infty(\bar x)=\bar u$. Finally, assume that $\nabla V_\infty(\bar x)=\bar\lambda$. Let $P_V\coloneqq\nabla^2V_\infty(\bar x)$, $K_\infty\coloneqq-D\pi_\infty(\bar x)$, $F_{\mathrm{cl}}\coloneqq\bar F-\bar G K_\infty$, and $M_\infty\coloneqq\nabla^2_{uu}[\ell+V_\infty\circ f](\bar x,\bar u)$. Then the following hold.
  \begin{itemize}
    \item[(i)] With $S=-V_\infty$, that is, with $P=-P_V$,
    \begin{equation}
      \label{eq:adv_hessian}
      \widetilde H_{\mathrm{ss}}(-P_V)=\begin{bmatrix}K_\infty^\top\\I_m\end{bmatrix}M_\infty\begin{bmatrix}K_\infty&I_m\end{bmatrix},
    \end{equation}
    which has rank at most $m$ and vanishes along $\delta u=-K_\infty\delta x$.
    \item[(ii)]    In addition, assume that $M_\infty\succ0$ and $\rho(F_{\mathrm{cl}})<1$. Let $\Omega\succ0$ be the solution of the Lyapunov equation $\Omega-F_{\mathrm{cl}}^\top\Omega F_{\mathrm{cl}}=I_n$, and for $\eta>0$ let $P_\eta\coloneqq-P_V+\eta\Omega$. Then $\widetilde H_{\mathrm{ss}}(P_\eta)\succ0$ for every $\eta\in(0,\eta_{\max})$, where
    \begin{align}
        \eta_{\max}\coloneqq\frac{\lambda_{\min}(M_\infty)}{\bigl\|\bar G^\top\Omega\bar G+\bar G^\top\Omega F_{\mathrm{cl}}F_{\mathrm{cl}}^\top\Omega\bar G\bigr\|}
    \end{align}
    (with $\eta_{\max}\coloneqq\infty$ if the denominator vanishes). Hence,~\eqref{eq:SD} holds for some $\nu>0$. Moreover, if $\bar H_N\succeq P_V$ for all $N$, then $\bar H_N+P_\eta\succeq\eta\Omega\succ0$. Finally, if $\bar H_0+G_0^\top P_V G_0\succ0$, then $\widetilde H_0(P_\eta)=\bar H_0-G_0^\top P_\eta G_0\succ0$ for all sufficiently small $\eta>0$. 
  \end{itemize}
\end{proposition}

The matrix $P_\eta$ is the Hessian at $\bar x$ of the storage function $S_\eta(x)=-V_\infty(x)+\frac\eta2(x-\bar x)^\top\Omega(x-\bar x)$, which satisfies $\nabla S_\eta(\bar x)=-\bar\lambda$. The two terms of $P_\eta$ play different roles. The value-function term $-P_V$ supplies the curvature $M_\infty\succ0$ transverse to the optimal feedback graph $u=\pi_\infty(x)$. On the other hand, the Lyapunov term $\eta\Omega$ supplies curvature $\eta I_n$ along the stable closed-loop dynamics $\delta x_{k+1}=F_{\mathrm{cl}}\,\delta x_k$. When $x_0=\bar x$, the matrix $\bar H_0+G_0^\top P_VG_0$ equals $M_\infty$, which is positive definite. By continuity, the condition also holds for all $x_0$ near $\bar x$. As a special case, it holds for all $x_0$ when $D_uf$ is constant and $\ell$ is separable in $x$ and $u$.

\section{Numerical Illustrations}
\label{sec:numerics}

\begin{figure*}[t!]
  \centering
  \begin{tikzpicture}[scale=0.95, >=stealth, every node/.style={font=\footnotesize}]
    \fill[blue!10] (-1.25,-1.55) -- (-1.25,0.45) -- (1.25,0.45) -- (1.25,-1.55)
      arc[start angle=0, end angle=-180, x radius=1.25, y radius=0.32] -- cycle;
    \draw[very thick] (-1.25,1.05) -- (-1.25,-1.55)
      arc[start angle=180, end angle=360, x radius=1.25, y radius=0.32] -- (1.25,1.05);
    \draw[thick] (-1.35,1.05) -- (1.35,1.05);
    \draw[blue!60!black, thick] (-1.25,0.45) -- (1.25,0.45);
    \draw[thick, fill=gray!20] (-0.32,1.15) rectangle (0.32,1.52);
    \node[font=\scriptsize] at (0,1.33) {M};
    \draw[thick] (0,1.15) -- (0,-1.05);
    \draw[very thick] (-0.58,-1.05) -- (0.58,-1.05);
    \draw[thick, fill=gray!30] (-0.65,-1.17) rectangle (-0.38,-0.93);
    \draw[thick, fill=gray!30] (0.38,-1.17) rectangle (0.65,-0.93);
    \node[blue!60!black, align=center] at (0,-0.25) {$A \xrightarrow{k_1} B \xrightarrow{k_2} C$\\$2A \xrightarrow{k_3} D$};
    \draw[very thick, teal!80!black, ->] (-2.45,0.82) -- (-0.88,0.82) -- (-0.88,0.52);
    \node[teal!80!black, align=center] at (-2.05,1.22) {feed $u$, $c_{Af}$};
    \draw[very thick, teal!80!black, ->] (1.25,-1.25) -- (2.35,-1.25);
    \node[teal!80!black, align=center] at (2.15,-0.80) {outflow $u$\\$(x_1,x_2)$};
    \node at (0,-2.35) {(a) Van de Vusse CSTR};
  \end{tikzpicture}
  \hspace{1.4cm}
  \begin{tikzpicture}[scale=0.95, >=stealth, every node/.style={font=\footnotesize}]
    \draw[thick] (-2.9,-1.55) -- (2.9,-1.55);
    \foreach \x in {-2.7,-2.3,-1.9,-1.5,-1.1,-0.7,-0.3,0.1,0.5,0.9,1.3,1.7,2.1,2.5}
      \draw (\x,-1.55) -- ++(-0.14,-0.17);
    \draw[dashed, gray] (0,-1.55) -- (0,1.55);
    \draw[dashed, gray] (-1.8,0.15) -- (1.8,0.15);
    \coordinate (C) at (0,0.15);
    \coordinate (L) at ($(C)+({-1.35*cos(18)},{-1.35*sin(18)})$);
    \coordinate (R) at ($(C)+({1.35*cos(18)},{1.35*sin(18)})$);
    \draw[very thick] (L) -- (R);
    \draw[thick, fill=blue!15] (C) circle (6.5pt);
    \draw[thick, fill=gray!30] (L) circle (3.5pt);
    \draw[thick, fill=gray!30] (R) circle (3.5pt);
    \draw[thick] ($(L)+({-0.42*cos(18)},{-0.42*sin(18)})+(0,0.12)$)
      -- ($(L)+({0.42*cos(18)},{0.42*sin(18)})+(0,0.12)$);
    \draw[thick] ($(R)+({-0.42*cos(18)},{-0.42*sin(18)})+(0,0.12)$)
      -- ($(R)+({0.42*cos(18)},{0.42*sin(18)})+(0,0.12)$);
    \draw[very thick, teal!80!black, ->] (L) -- ++({-0.95*sin(18)},{0.95*cos(18)})
      node[above left, teal!80!black] {$u_1$};
    \draw[very thick, teal!80!black, ->] (R) -- ++({-0.95*sin(18)},{0.95*cos(18)})
      node[above left, teal!80!black] {$u_2$};
    \draw[<->, gray!80!black] ($(C)+({0.18*sin(18)},{-0.18*cos(18)})$)
      -- ($(R)+({0.18*sin(18)},{-0.18*cos(18)})$)
      node[midway, below right, font=\scriptsize] {$l_a$};
    \draw[very thick, red!75!black, ->] (C) -- ++(0,-0.98) node[right, red!75!black] {$m\mathrm{g}$};
    \draw[->] ($(C)+(0.68,0)$) arc[start angle=0, end angle=18, radius=0.68];
    \node at ($(C)+(0.92,0.16)$) {$\theta$};
    \node[gray!75!black] at (2.15,-0.22) {$(p_x,p_z)$};
    \node at (0,-2.35) {(b) Planar quadrotor};
  \end{tikzpicture}
  \caption{Benchmark systems. (a) Isothermal CSTR with reactions $A\to B\to C$ and $2A\to D$, dilution rate $u$, feed concentration $c_{Af}$, and concentrations $(x_1,x_2)$. (b) Planar quadrotor with position $(p_x,p_z)$, pitch angle $\theta$, arm length $l_a$, rotor thrusts $(u_1,u_2)$, and gravity $m\mathrm{g}$.}
  \label{fig:schematics}
\end{figure*}
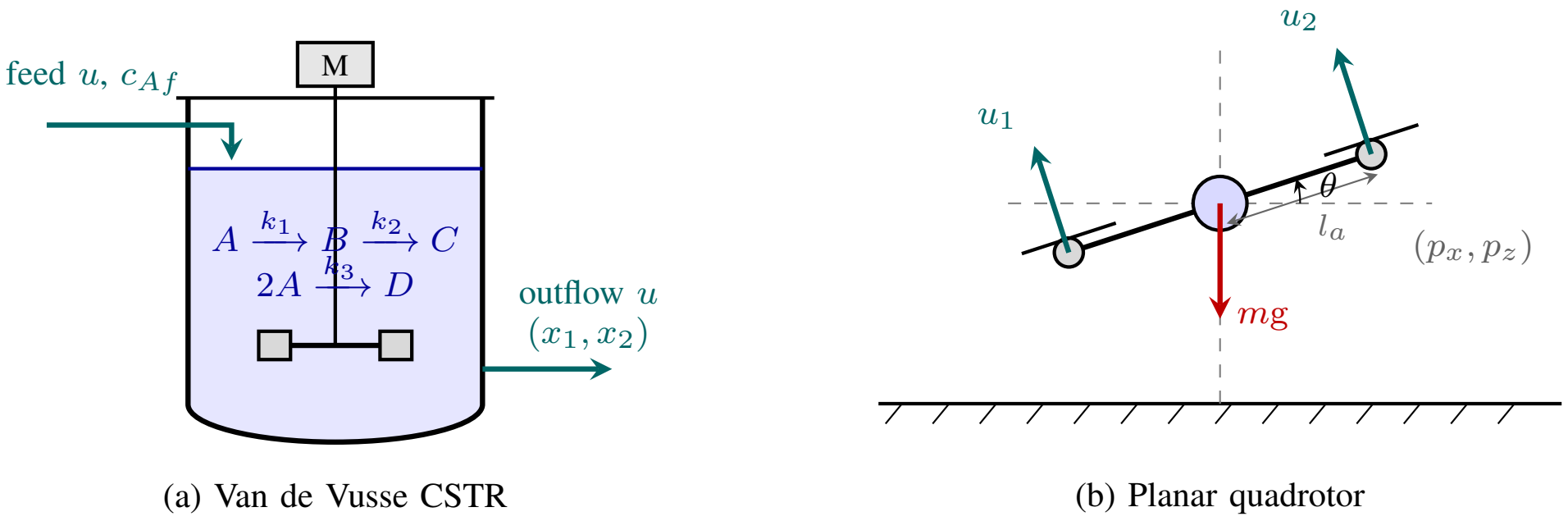
We illustrate our theoretical results on two nonlinear dynamics benchmarks (Fig.~\ref{fig:schematics}). The first is the isothermal Van de Vusse continuous stirred-tank reactor (CSTR) 
equipped
with a nonconvex 
stage cost~\cite{vandevusse1964plug,kravaris1990nonlinear,doyle1995nonlinear}. Its steady-state Hessian $\bar H_{\mathrm{ss}}$ is indefinite. Thus Assumption~\ref{assum:dissipativity} holds only with a suitable nonzero storage matrix $P$. The second is a 6D planar quadrotor~\cite{hauser1992nonlinear,singh2023robust,tedrake2023underactuated} with 
an unstable open-loop linearization.

\subsection{Isothermal CSTR with Economic Stage Cost}
\label{sec:cstr}
Consider the classical isothermal Van de Vusse CSTR~\cite{vandevusse1964plug,kravaris1990nonlinear,doyle1995nonlinear} in which the series-parallel reactions $A \xrightarrow{k_1} B \xrightarrow{k_2} C$ and $2A \xrightarrow{k_3} D$ take place in a reactor fed with reactant $A$ at concentration $c_{Af}=10$\,mol/L. Let $x=(x_1,x_2)$ denote the concentrations of $A$ and $B$ (mol/L) and $u>0$ be the dilution rate ($\mathrm{min}^{-1}$). We use the kinetic parameters $k_1=5/6\,\mathrm{min}^{-1}$ ($50\,\mathrm{h}^{-1}$), $k_2=5/3\,\mathrm{min}^{-1}$ ($100\,\mathrm{h}^{-1}$), and $k_3=1/6\,\mathrm{L}/(\mathrm{mol}\cdot\mathrm{min})$ ($10\,\mathrm{L}/(\mathrm{mol}\cdot\mathrm{h})$) from~\cite{kravaris1990nonlinear,doyle1995nonlinear}. The dynamics using explicit Euler discretization with step $\Delta t=0.10$\,min are
\begin{equation}
  \label{eq:cstr}
  f(x,u)=\begin{bmatrix}
    x_1+\Delta t\bigl(-k_1 x_1 - k_3 x_1^2 + (c_{Af}-x_1)u\bigr)\\
    x_2+\Delta t\bigl(k_1 x_1 - k_2 x_2 - x_2 u\bigr)
  \end{bmatrix}.
\end{equation}

Following the economic MPC literature~\cite{angeli2012average,faulwasser2018economic,zanon2018economic}, we use the stage cost $\ell(x,u)=-u x_2+c_u u^2$ with $c_u=0.60$. The cost rewards the production rate $u x_2$ of the desired intermediate species $B$ and penalizes the dilution rate as a pumping cost. Unless stated otherwise, we take the terminal cost $\phi_N(x)=\frac{1}{4}\|x\|^2$, for which $\nabla\phi_N(\bar x)\neq\bar\lambda$, and the initial state $x_0=(2.0,0.5)$\,mol/L. Solving the steady-state KKT system~\eqref{eq:steady_kkt} numerically yields the steady state and costate
\[
  \begin{aligned}
  \bar x&\approx(4.2022,1.2604)\,\mathrm{mol/L},\quad \bar u\approx 1.1116\,\mathrm{min}^{-1},\\
  \bar\lambda&\approx(-0.9966,-4.0011),
  \end{aligned}
\]
with boundary residuals $\|r_0\|\approx 1.73$ and $\|r_N\|\approx 5.57$. Finite-horizon problems are solved by sparse Newton iterations on~\eqref{eq:kkt}.

\begin{figure*}[t]
  \centering
  \includegraphics[width=0.99\textwidth]{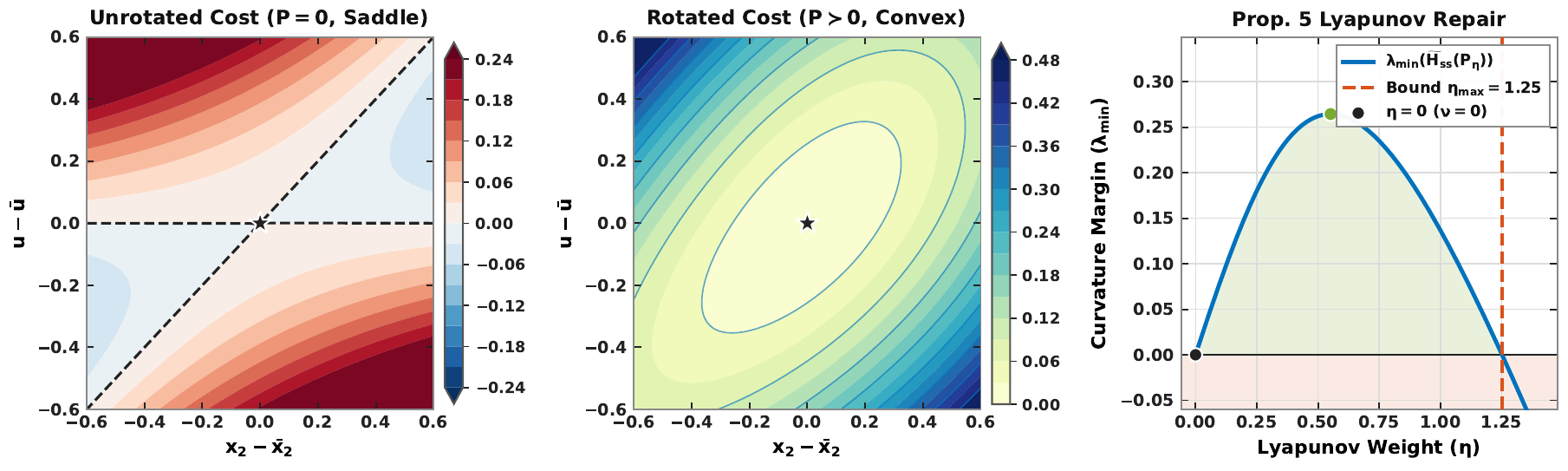}
  \caption{Storage rotation on the Van de Vusse CSTR. (a) Unrotated cost slice ($P=0$, indefinite saddle). (b) Rotated stage cost with $P=P_{\eta^\star}$ from Prop. \ref{prop:value_storage} (strictly convex, $\nu\approx 0.264$). (c) Curvature margin $\lambda_{\min}(\widetilde H_{\mathrm{ss}}(P_\eta))$ versus $\eta$, matching $\eta_{\max}\approx 1.252$.}
  \label{fig:cstr_rotation}
\end{figure*}

We note that Assumptions~\ref{assum:regularity}--\ref{assum:controllability} hold, and Assumption~\ref{assum:lipschitz} holds on any bounded neighborhood. Since $\ell$ is bilinear in $(x_2,u)$ without a quadratic state penalty, the steady-state Hessian is indefinite, $\lambda_{\min}(\bar H_{\mathrm{ss}})\approx -0.254$ (Fig.~\ref{fig:cstr_rotation}(a)), and Assumption~\ref{assum:dissipativity} fails with $P=0$. Instead, we use the storage matrix $P_\eta=-P_V+\eta\Omega$ from Prop. \ref{prop:value_storage}, with $P_V$ obtained from the Riccati equation of the linear-quadratic approximation at the steady state. Here, $M_\infty\approx1.20\succ0$ and $\rho(F_{\mathrm{cl}})\approx0.80<1$, so the proposition applies with $\eta_{\max}\approx1.252$. We choose $\eta^\star\approx0.552$, which makes the rotated stage cost strictly convex (Fig.~\ref{fig:cstr_rotation}(b)).  Assumption~\ref{assum:dissipativity} then holds with $\nu\approx0.264$. The initial block is $\widetilde H_0\approx0.63$, and the terminal block $\widetilde H_N$ for $\phi_N(x)=\frac14\|x\|^2$ has eigenvalues $1.30$ and $2.50$. Fig.~\ref{fig:cstr_rotation}(c) confirms that $\lambda_{\min}(\widetilde H_{\mathrm{ss}}(P_\eta)) > 0$ across $(0,\eta_{\max})$ and vanishes at $\eta_{\max}\approx 1.252$.

\begin{figure*}[t]
  \centering
  \includegraphics[width=0.98\textwidth]{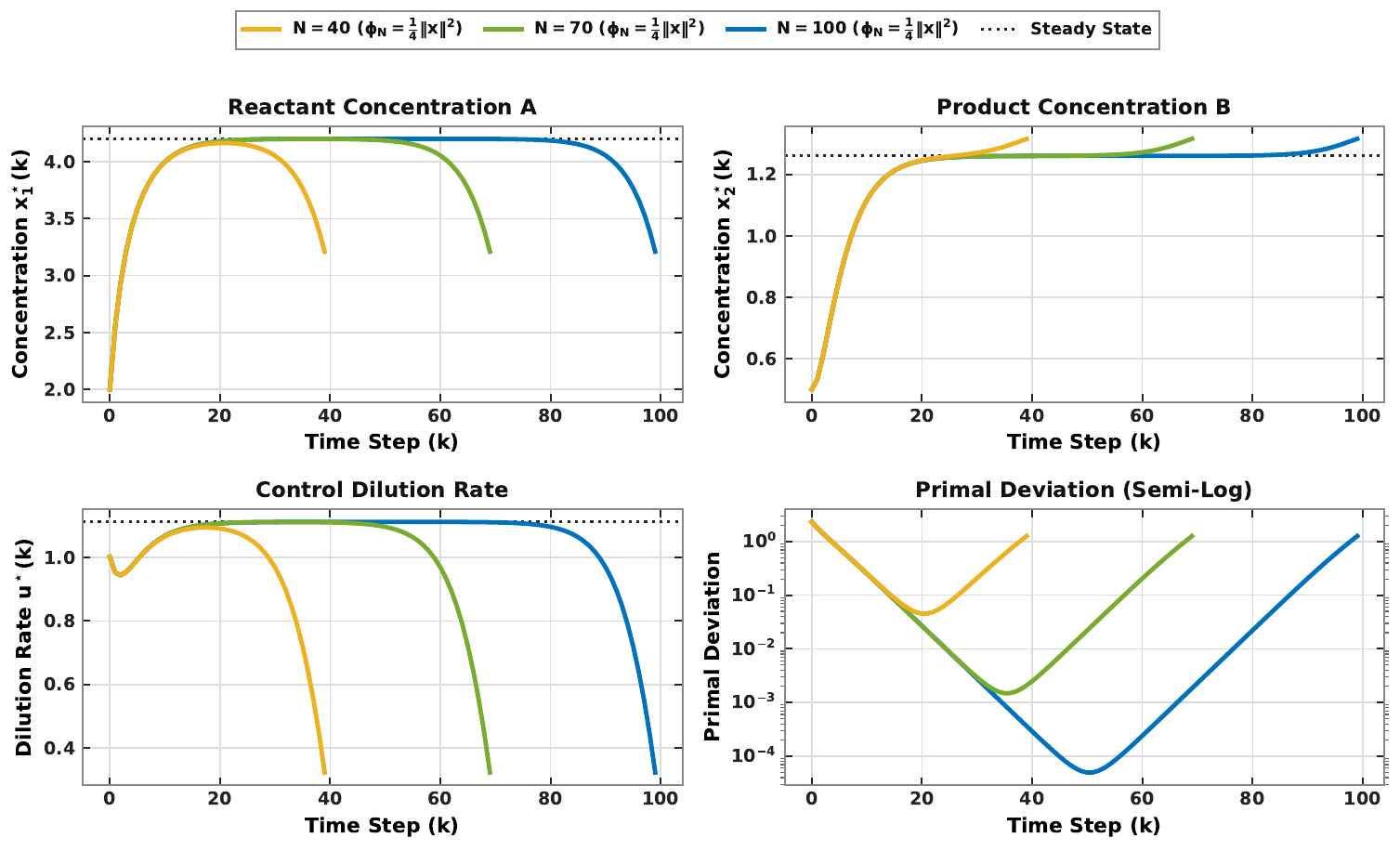}
  \caption{Isothermal CSTR ($\Delta t=0.10$\,min) for $N\in\{40,70,100\}$ with $\phi_N(x)=\frac{1}{4}\|x\|^2$. Dotted lines mark the optimal steady state $(\bar x_1,\bar x_2,\bar u)\approx(4.202,1.260,1.112)$. (a)-(c) Concentrations and dilution rate. (d) Primal deviation $\|(x_k^\star-\bar x,u_k^\star-\bar u)\|$ on a logarithmic scale.}
  \label{fig:cstr}
\end{figure*}

\begin{figure*}[t]
  \centering
  \includegraphics[width=0.98\textwidth]{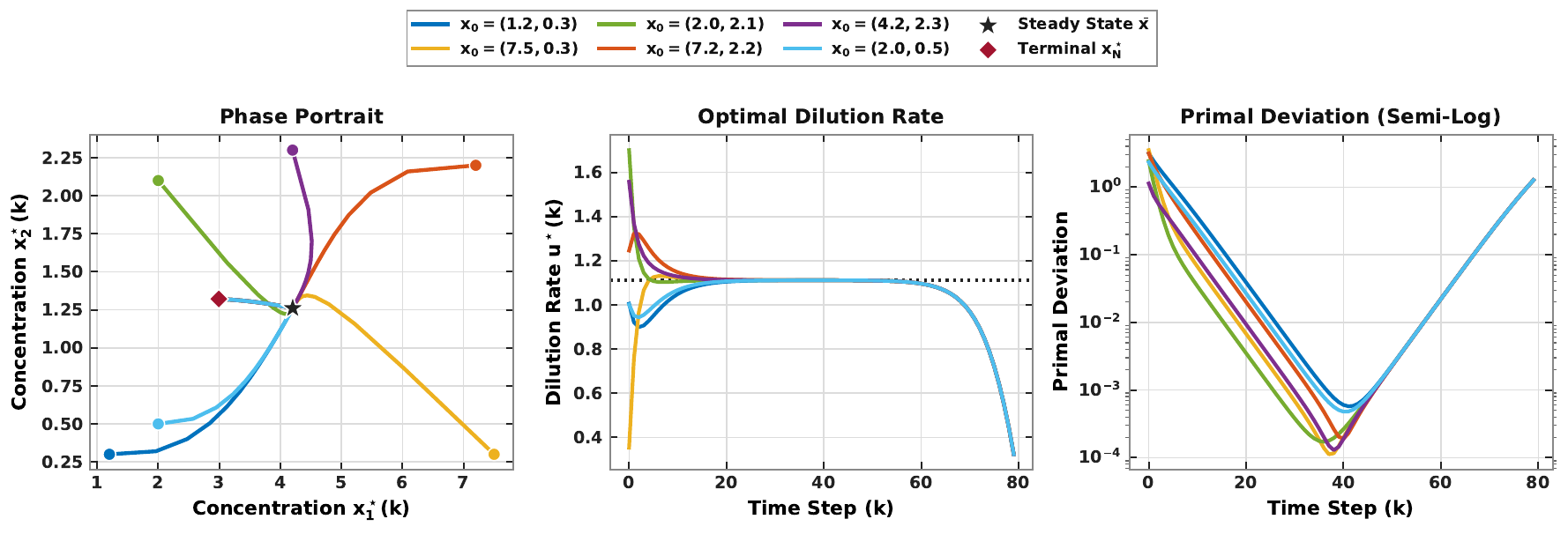}
  \caption{Separation of boundary contributions on the CSTR ($N=80$, $\phi_N(x)=\frac{1}{4}\|x\|^2$) for six initial states. (a) Phase portrait showing all trajectories entering $\bar x$ (star) and exiting along a shared departure phase to $x_N^\star\approx(2.99,1.32)$ (diamond). (b) Dilution rate $u^\star(k)$. (c) Primal deviation on a logarithmic scale.}
  \label{fig:cstr_multi_ic}
\end{figure*}

Fig.~\ref{fig:cstr} shows the solutions for $N\in\{40,70,100\}$ with $\phi_N(x)=\frac{1}{4}\|x\|^2$. The approach phases coincide across horizons. The departure phases coincide when aligned at $k=N$, ending at $x_N^\star\approx(2.99,1.32)$. In panel~(d), the deviation on a logarithmic scale decays linearly away from both ends, as predicted by~\eqref{eq:turnpike}, and its interior minimum decreases geometrically with $N$. Fig.~\ref{fig:cstr_multi_ic} varies $x_0$ over six initial concentration pairs at $N=80$, with the same $\phi_N$. Changing $x_0$ changes $r_0$ and leaves $r_N$ unchanged. In agreement with the separated bound~\eqref{eq:turnpike}, all six trajectories reach $\bar x$ along different approach phases and leave it along the same departure phase to $x_N^\star$.

\begin{figure*}[t]
  \centering
  \includegraphics[width=0.98\textwidth]{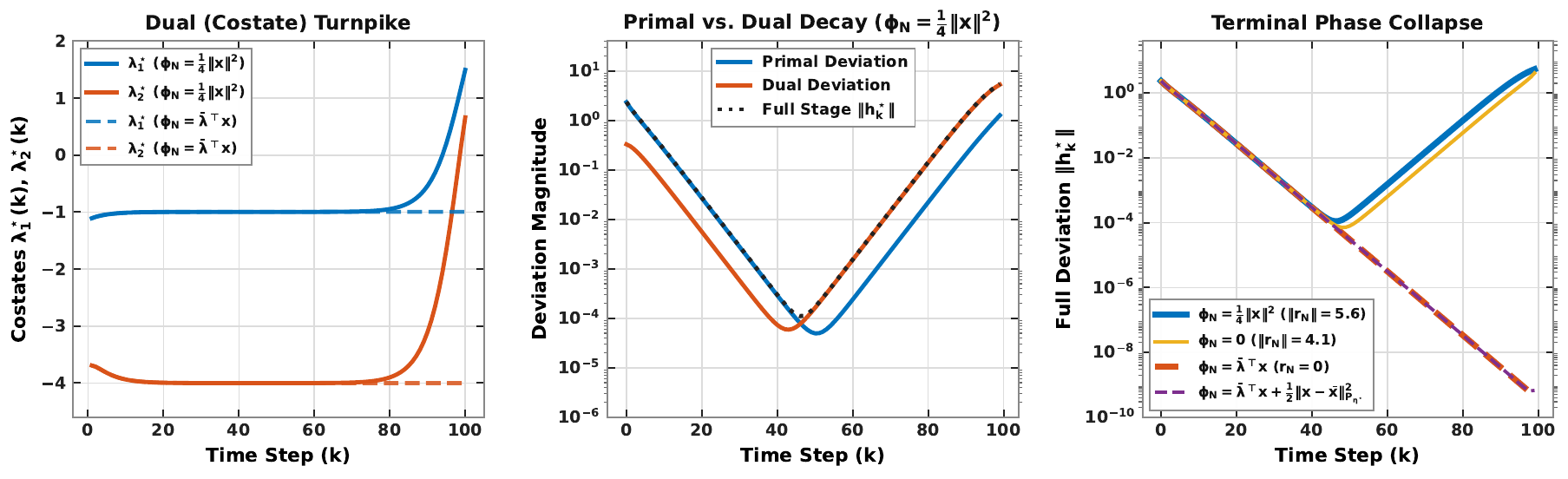}
  \caption{Primal-dual turnpike and terminal phase collapse on the CSTR ($N=100$). (a) Costates $\lambda_1^\star,\lambda_2^\star$ 
  under $\phi_N(x)=\frac{1}{4}\|x\|^2$ (solid) and $\phi_N(x)=\bar\lambda^\top x$ (dashed). (b) Primal, dual, and full stage-vector deviations for $\phi_N(x)=\frac{1}{4}\|x\|^2$. (c) Full deviation $\|h_k^\star\|$ across 4 terminal penalties.}
  \label{fig:cstr_primal_dual}
\end{figure*}

Fig.~\ref{fig:cstr_primal_dual} examines the dual trajectory and the disappearance of the departure phase at $N=100$. Under $\phi_N(x)=\frac{1}{4}\|x\|^2$, the primal and dual deviations decay at the same exponential rate, and the mismatch between $\nabla\phi_N(\bar x)$ and the terminal costate $\bar\lambda$ drives the departure phase (Fig.~\ref{fig:cstr_primal_dual}(a)--(b)). Fig.~\ref{fig:cstr_primal_dual}(c) compares four terminal costs. The two penalties with $\nabla\phi_N(\bar x)\neq\bar\lambda$, namely $\phi_N(x)=\frac{1}{4}\|x\|^2$ and $\phi_N\equiv 0$, produce pronounced departure phases. The two gradient-matched penalties, $\phi_N(x)=\bar\lambda^\top x$ and $\phi_N(x)=\bar\lambda^\top x+\frac{1}{2}\|x-\bar x\|_{P_{\eta^\star}}^2$, satisfy $r_N=0$ and remove the departure phase, reducing $\|h_{N-1}^\star\|$ below $10^{-9}$, as discussed after Thm. \ref{thm:arc_law}. 

\begin{figure}
  \centering
  \includegraphics[width=0.92\columnwidth]{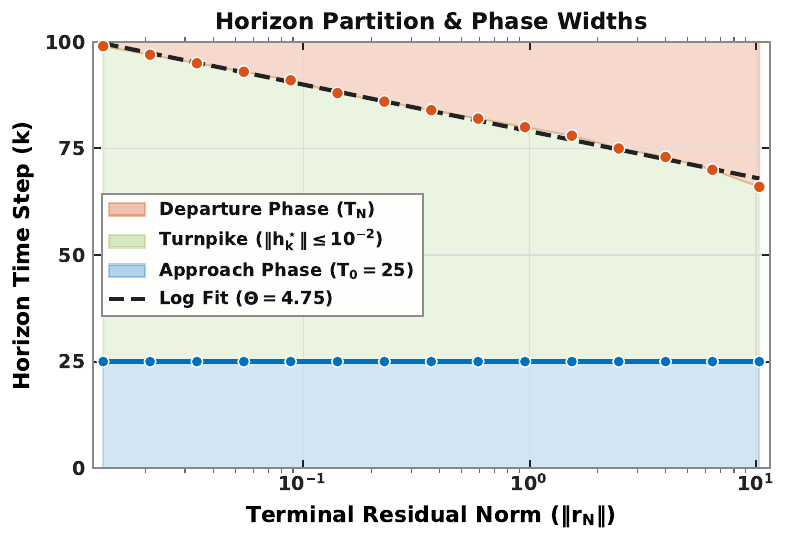}
\caption{Verification of Thm. \ref{thm:arc_law} on the Van de Vusse CSTR ($N=100$, $\varepsilon=10^{-2}$) under $\phi_N(x)=(1-\beta)\bar\lambda^\top x$. The horizon partitions into the approach (constant width $25$), interior, and departure phases. The departure phase's width grows as $\Theta_{\mathrm{emp}}\ln\|r_N\|$ with $\Theta_{\mathrm{emp}}=4.75$.}
  \label{fig:cstr_arclaw}
\end{figure}

Finally, we test the phase bounds of Thm. \ref{thm:arc_law}. We fix $N=100$ and $\varepsilon=10^{-2}$ and vary $\phi_N(x)=(1-\beta)\bar\lambda^\top x$ over $\beta\in[10^{-2.5},10^{0.4}]$. This varies $\|r_N\|=\beta\|\bar\lambda\|$ while $r_0$ is fixed. By Thm. \ref{thm:arc_law}, the departure width is bounded by $\Theta\ln_+(4C\|r_N\|/\varepsilon)$, which is linear in $\ln\|r_N\|$ with slope $\Theta$. As shown in Fig.~\ref{fig:cstr_arclaw}, the observed approach width stays constant at $25$ steps, while the observed departure width is also linear in $\ln\|r_N\|$, with slope $\Theta_{\mathrm{emp}}=4.75$, and vanishes as $\|r_N\|\to 0$. For comparison, the closed-loop matrix $F_{\mathrm{cl}}$ of the Riccati feedback at the steady state has $\rho(F_{\mathrm{cl}})\approx0.80$, whose decay length $1/\ln(1/\rho(F_{\mathrm{cl}}))\approx4.4$ is close to $\Theta_{\mathrm{emp}}$.

\subsection{Planar Quadrotor}
\label{sec:quadrotor}
We consider a 6D planar quadrotor~\cite{hauser1992nonlinear,singh2023robust,tedrake2023underactuated} with state $x=(p_x,v_x,p_z,v_z,\theta,\omega)\in\R^6$ (2D position and velocity, pitch angle, and angular rate) and rotor thrusts $u=(u_1,u_2)\in\R^2$. We set $m=0.486$\,kg, $J=0.00383$\,kg$\cdot$m$^2$, $l_a=0.25$\,m, and $\mathrm{g}=9.81$\,m/s$^2$ from~\cite{singh2023robust,tedrake2023underactuated}, and use explicit Euler discretization with $\Delta t=0.04$\,s. The dynamics are given by
\begin{subequations}
\begin{align}
    p_{x,k+1}&=p_{x,k}+\Delta t\,v_{x,k},\\
  v_{x,k+1}&=v_{x,k}-\Delta t\,\tfrac{u_{1,k}+u_{2,k}}{m}\sin\theta_k,\\
  p_{z,k+1}&=p_{z,k}+\Delta t\,v_{z,k},\\
  v_{z,k+1}&=v_{z,k}+\Delta t\bigl(\tfrac{u_{1,k}+u_{2,k}}{m}\cos\theta_k-\mathrm{g}\bigr),\\
  \theta_{k+1}&=\theta_k+\Delta t\,\omega_k,\\
  \omega_{k+1}&=\omega_k+\Delta t\,\tfrac{l_a}{J}(u_{1,k}-u_{2,k}).
\end{align}
\end{subequations}
The stage cost balances station-keeping about $x_{\mathrm{ref}}=(0,0,1,0,0,0)$ against rotor thrust energy and is given by
\begin{align}
    \ell(x,u)=\tfrac{1}{2}(x-x_{\mathrm{ref}})^\top Q(x-x_{\mathrm{ref}})+\tfrac{r_u}{2}\|u\|^2,
\end{align}
with $Q=\diag(2,1,2,1,1,0.5)$ and $r_u=0.25$. Solving~\eqref{eq:steady_kkt} numerically yields the steady state and costate
\[
  \begin{aligned}
  \bar x&=(0,0,1,0,0,0),\quad \bar u\approx(2.3838,2.3838)\,\mathrm{N},\\
  \bar\lambda&\approx(0,0,0,-7.2409,0,0).
  \end{aligned}
\]
All eigenvalues of the linearization $\bar F$ equal $1$, 
so the open-loop system is not stable. The pair $(\bar F,\bar G)$ is stabilizable. Assumption~\ref{assum:dissipativity} holds directly with $P=0$ and 
$\nu=0.25$, and the terminal cost satisfies $\nabla\phi_N(\bar x)=0\neq\bar\lambda$. For the initial state $x_0=(-1,0,0.3,0,0.2,0)$, the boundary residuals are $\|r_0\|\approx 1.240$ and $\|r_N\|\approx 7.241$.

\begin{figure*}[t]
  \centering
  \includegraphics[width=0.99\textwidth]{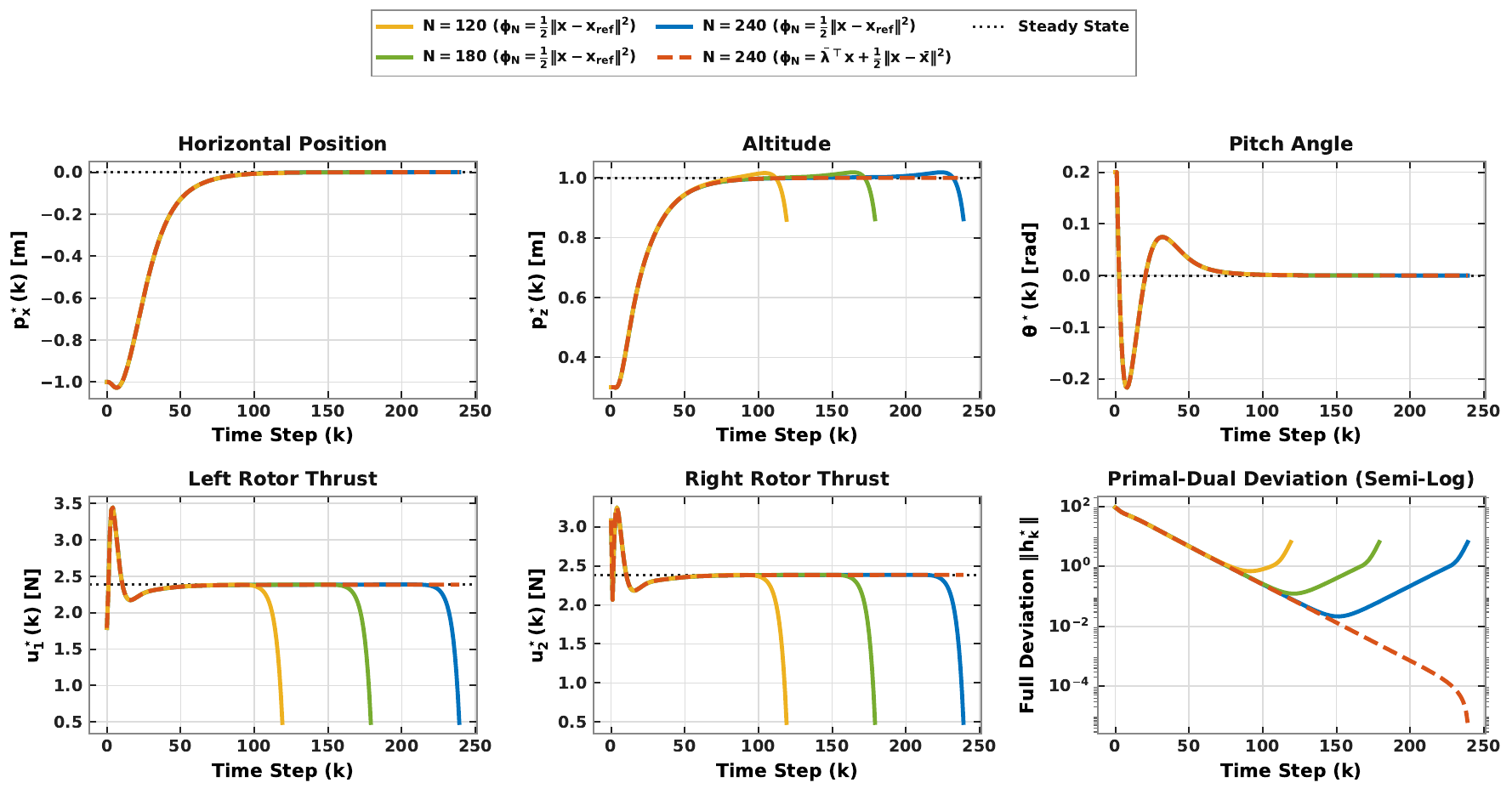}
  \caption{Planar quadrotor ($n=6,m=2$, open-loop unstable) for $N\in\{120,180,240\}$ with $\phi_N(x)=\frac{1}{2}\|x-x_{\mathrm{ref}}\|^2$ (solid) and $N=240$ with $\phi_N(x)=\bar\lambda^\top x+\frac{1}{2}\|x-\bar x\|^2$ (dashed). (a)-(c) Horizontal position, altitude, and pitch angle. (d)-(e) Left and right rotor thrusts. (f) Full primal-dual deviation $\|h_k^\star\|$ on a logarithmic scale.}
  \label{fig:quadrotor}
\end{figure*}

Fig.~\ref{fig:quadrotor} compares the terminal cost $\phi_N(x)=\frac{1}{2}\|x-x_{\mathrm{ref}}\|^2$ for $N\in\{120,180,240\}$ with the gradient-matched cost $\phi_N(x)=\bar\lambda^\top x+\frac{1}{2}\|x-\bar x\|^2$ at $N=240$. The rotor thrusts remain strictly positive in all runs. Under the first penalty, the vehicle follows a transient into hovering behaviors that do not depend on the horizon, and throttles down near $k=N$. The minimum deviation $\min_k\|h_k^\star\|$ decreases from $6.93\times 10^{-1}$ ($N=120$) to $1.23\times 10^{-1}$ ($N=180$) and $2.13\times 10^{-2}$ ($N=240$), by a nearly constant factor of $0.18$ for each increase of $N$ by $60$. This is consistent with the exponential decrease in $N$ of the tolerance certified by our theorem. The gradient-matched cost removes the departure phase and reduces $\|h_{N-1}^\star\|$ at $N=240$ to $5.96\times 10^{-6}$, as discussed after Thm. \ref{thm:arc_law}.

\section{Conclusion}
\label{sec:conclusion}
We studied the turnpike property of discrete-time nonlinear optimal control problems through the lens of boundary sensitivity, exploiting the observation that the repeated steady-state primal-dual sequence satisfies the KKT conditions except possibly at the horizon boundaries.
By linearizing the optimality system at this reference, 
we showed that under conditions that can be checked \textit{a priori}, the KKT matrix becomes uniformly well-conditioned with inverse blocks that decay exponentially, for every horizon length.
Building on these properties, we derived an asymmetric exponential turnpike bound with separate contributions from the two ends and established, under sufficiently small boundary residuals, the existence, local uniqueness, and strict local optimality of a solution satisfying this bound.
The resulting bound yields horizon-independent estimates of the approach and departure phase durations, their asymmetry, and a sufficient horizon length for a nonempty plateau.
Experiments on a nonconvex reactor and a planar quadrotor illustrate the separation of the approach and departure phases and the behavior of each phase.

The work can be extended in various directions. 
First, our bound does not distinguish primal and dual components. Direction-aware bounds with end-specific rates would sharpen the predictions for the primal trajectory. Second, our guarantees are local. Combining our analysis with dissipativity-based global turnpike results is a natural next step. Finally, extensions to problems with state and input constraints, where the KKT system contains complementarity conditions, are of clear practical interest.

\section*{Acknowledgements}
ChatGPT (OpenAI) was used to check the manuscript for grammatical, notational, and potential technical errors and to generate code for the experiments. The authors reviewed and verified all AI-assisted content and take full responsibility for the article's accuracy, originality, and integrity.

\appendix

This appendix contains the deferred proofs and auxiliary lemmas for Sec. \ref{sec:kkt_structure}--\ref{sec:turnpike} and~\ref{sec:value}.

\subsection{Proof of Prop. \ref{prop:ulicq}}
\label{app:prop_ulicq}

Let $\mathbf b=\col(b_0,\dots,b_{N-1})\in\R^{Nn}$. By~\eqref{eq:A_blocks}, $\bar A\,\delta\bw=\mathbf b$ if and only if
\begin{subequations}
  \label{eq:A_recursion}
  \begin{align}
  \delta x_1&=G_0\delta u_0-b_0, \label{eq:A_recursion_init}\\
  \delta x_{k+1}&=\bar F\delta x_k+\bar G\delta u_k-b_k,\quad 1\le k\le N-1. \label{eq:A_recursion_step}
  \end{align}
\end{subequations}
Let $\Gamma$, $C_\Gamma$ and $r$ be as in Prop. \ref{prop:ulicq}, and set $F_\Gamma\coloneqq\bar F+\bar G\Gamma$. We choose $\delta u_0\coloneqq0$ and $\delta u_k\coloneqq\Gamma\,\delta x_k$ for $1\le k\le N-1$. Then~\eqref{eq:A_recursion_step} becomes $\delta x_{k+1}=F_\Gamma\,\delta x_k-b_k$, and by induction
\begin{equation}
  \label{eq:dx_conv}
  \delta x_k=-\sum_{s=0}^{k-1}F_\Gamma^{\,k-1-s}\,b_s,\qquad 1\le k\le N.
\end{equation}

From~\eqref{eq:dx_conv}, using $\|F_\Gamma^{\,i}\|\le C_\Gamma r^{\,i},$ we obtain $\|\delta x_k\|\le C_\Gamma\sum_{s=0}^{k-1}r^{\,k-1-s}\|b_s\|$ 
and by Young's convolution inequality,
\begin{align}
    \Bigl(\sum_{k=1}^N\|\delta x_k\|^2\Bigr)^{1/2}\le\frac{C_\Gamma}{1-r}\,\|\mathbf b\|.
\end{align}
Since $\delta u_0=0$ and $\|\delta u_k\|\le\|\Gamma\|\,\|\delta x_k\|$ for $k\ge1$, 
we have
\begin{align}
    \|\delta\bw\|\le\frac{(1+\|\Gamma\|)\,C_\Gamma}{1-r}\,\|\mathbf b\|=\frac{1}{\gamma}\,\|\mathbf b\|.
\end{align}
This holds for every $\mathbf b$, so $\bar A$ has a right inverse of norm at most $1/\gamma$. Applying it with $\mathbf b\coloneqq\boldsymbol\mu\in\R^{Nn}$ gives $\|\boldsymbol\mu\|^2=\boldsymbol\mu^\top\bar A\,\delta\bw\le\|\bar A^\top\boldsymbol\mu\|\,\|\delta\bw\|\le\|\bar A^\top\boldsymbol\mu\|\,\|\boldsymbol\mu\|/\gamma$. Thus, $\|\bar A^\top\boldsymbol\mu\|\ge\gamma\|\boldsymbol\mu\|$ and $\sigma_{\min}(\bar A)\ge\gamma$.

\subsection{Auxiliary Lemmas and Proof of Prop. \ref{prop:kkt_decay}}
\label{app:prop_kkt_decay}

\begin{lemma}[Block Tridiagonal Structure]
  \label{lem:banded}
  Under Assumption~\ref{assum:regularity}, $\Kt=D\bR(\bar\bz)$ is symmetric and $[\Kt]_{ij}=0$ whenever $|i-j|>1$. The diagonal blocks are $[\Kt]_{NN}=\bar H_N$,
  \begin{align}
      [\Kt]_{00}=\begin{bmatrix}\bar H_0&G_0^\top\\G_0&0\end{bmatrix},\quad
    [\Kt]_{kk}=\begin{bmatrix}\bar H_{\mathrm{ss}}&[\bar F\ \bar G]^\top\\ [\bar F\ \bar G]&0\end{bmatrix},
  \end{align}
  for $1\le k\le N-1$. For $0\le k\le N-1$, the only nonzero entries of $[\Kt]_{k,k+1}=[\Kt]_{k+1,k}^\top$ form the block $-I_n$ in the rows of $g_k$ and the columns of $x_{k+1}$.
\end{lemma}
\begin{proof}
By~\eqref{eq:stage_residual}, $R_0$ depends only on $z_0$ and $x_1$; for $1\le k\le N-1$, $R_k$ depends only on $z_k$, $\lambda_k$ (through $-\lambda_k$), and $x_{k+1}$ (through $-x_{k+1}$); and $R_N$ depends only on $x_N$ and $\lambda_N$. Evaluating $D\bR$ at $\bar\bz$ gives the sparsity pattern and blocks~\eqref{eq:H_blocks}. Symmetry holds because $\bar K$ is a Hessian and $\Pi$ is a permutation.
\end{proof}

\begin{lemma}[KKT Singular Value Bounds]
  \label{lem:cond}
  Suppose that Assumption~\ref{assum:regularity} holds, that $\delta\bw^\top\bar H\,\delta\bw\ge c\|\delta\bw\|^2$ for all $\delta\bw\in\ker\bar A$, and that $\sigma_{\min}(\bar A)\ge\gamma$, with $c$ and $\gamma$ from~\eqref{eq:c_def} and~\eqref{eq:gamma_def}. Then $\underline\sigma\le\sigma_{\min}(\bar K)\le\|\bar K\|\le\overline\sigma$ with $\underline\sigma,\overline\sigma$ from~\eqref{eq:cond_constants}.
\end{lemma}
\begin{proof}
{For the upper bound, since $\bar H=\blkdiag(\bar H_0,\bar H_{\mathrm{ss}},\dots,\bar H_{\mathrm{ss}},\bar H_N)$, Assumption~\ref{assum:regularity} gives $\|\bar H\|\le\max\{\|\bar H_0\|,\|\bar H_{\mathrm{ss}}\|,M_\phi\}$. By~\eqref{eq:A_blocks}, $\bar A$ is the sum of three matrices collecting $\bar F$, $\bar G$ (with $G_0$ at $k=0$), and $-I_n$, each with at most one nonzero block per block row and column, so $\|\bar A\|\le2M_f+1$. Hence $\|\bar K\|\le\|\bar H\|+\|\bar A\|\le\overline\sigma$.}

For the lower bound, let $\bar K\col(\mathbf p,\boldsymbol\mu)=\col(\mathbf y_1,\mathbf y_2)$, so $\mathbf y_1=\bar H\mathbf p+\bar A^\top\boldsymbol\mu$ and $\mathbf y_2=\bar A\mathbf p$. Decompose $\mathbf p=\mathbf p_0+\mathbf p_\perp$ with $\mathbf p_0\in\ker\bar A$ and $\mathbf p_\perp\in\mathrm{range}(\bar A^\top)$, and let $\Pi_0$ be the orthogonal projector onto $\ker\bar A$. Since $\bar A\mathbf p_\perp=\mathbf y_2$ and $\sigma_{\min}(\bar A)\ge\gamma$, we get $\|\mathbf p_\perp\|\le\gamma^{-1}\|\mathbf y_2\|$. Since $\Pi_0\bar A^\top=0$, we have $\Pi_0\mathbf y_1=\Pi_0\bar H\mathbf p_0+\Pi_0\bar H\mathbf p_\perp$, and the curvature bound gives
\begin{align}
    c\|\mathbf p_0\|^2\le\mathbf p_0^\top\Pi_0\bar H\mathbf p_0\le\|\mathbf p_0\|\bigl(\|\mathbf y_1\|+\overline\sigma\|\mathbf p_\perp\|\bigr),
\end{align}
whence $\|\mathbf p\|\le c^{-1}\|\mathbf y_1\|+\gamma^{-1}(1+\overline\sigma/c)\|\mathbf y_2\|$. Moreover, $\bar A^\top\boldsymbol\mu=\mathbf y_1-\bar H\mathbf p$ and $\bar A\bar A^\top\succeq\gamma^2I$ yield $\|\boldsymbol\mu\|\le\gamma^{-1}(\|\mathbf y_1\|+\overline\sigma\|\mathbf p\|)$. Bounding $\|\mathbf y_1\|$ and $\|\mathbf y_2\|$ by $\|\col(\mathbf y_1,\mathbf y_2)\|$ gives $\|\col(\mathbf p,\boldsymbol\mu)\|\le\Lambda\|\col(\mathbf y_1,\mathbf y_2)\|$, that is, $\sigma_{\min}(\bar K)\ge\underline\sigma$.
\end{proof}

\paragraph*{Proof of Prop. \ref{prop:kkt_decay}}
Props. \ref{prop:usosc} and~\ref{prop:ulicq} and Lemma~\ref{lem:cond} give $\underline\sigma\le\sigma_{\min}(\bar K)\le\|\bar K\|\le\overline\sigma$. Since $\Pi$ is orthogonal, $\Kt$ has the same singular values, and $\Kt^2 \succ 0$ with spectrum in $[\underline\sigma^2,\overline\sigma^2]$. By Lemma~\ref{lem:banded}, $[p(\Kt^2)]_{ij}=0$ whenever $|i-j|>2d$ for any polynomial $p$ of degree $\leq d$. By Chebyshev's theorem on the best uniform approximation of $1/x$ on $[\underline\sigma^2,\overline\sigma^2]$~\cite{demko1984decay}, for every $d\ge0$ there is a polynomial $p_d$ of degree $\leq d$ with
\begin{align}
    \max_{x\in[\underline\sigma^2,\overline\sigma^2]}\Bigl|\frac1x-p_d(x)\Bigr|\le\frac{(\underline\sigma+\overline\sigma)^2}{2\underline\sigma^2\overline\sigma^2}\rho^{2(d+1)}.
\end{align}
For $i\ne j$, taking $d\coloneqq\lceil|i-j|/2\rceil-1$ gives $[p_d(\Kt^2)]_{ij}=0$ and $2(d+1)\ge|i-j|$, so $\|[\Kt^{-2}]_{ij}\|=\|[\Kt^{-2}-p_d(\Kt^2)]_{ij}\|\le\frac{(\underline\sigma+\overline\sigma)^2}{2\underline\sigma^2\overline\sigma^2}\rho^{|i-j|}$, while $\|[\Kt^{-2}]_{ii}\|\le\underline\sigma^{-2}$. Thus $\|[\Kt^{-2}]_{ij}\|\le C_M\rho^{|i-j|}$. Finally, since $\Kt^{-1}=\Kt\,\Kt^{-2}$ is block tridiagonal, $[\Kt^{-1}]_{ij}=\sum_{|k-i|\le1}[\Kt]_{ik}[\Kt^{-2}]_{kj}$ has at most three terms, each bounded by $\overline\sigma C_M\rho^{|i-j|-1}$, yielding~\eqref{eq:kkt_decay}.
\hfill$\blacksquare$

\subsection{Proofs of Lemmas~\ref{lem:remainder} and~\ref{lem:conv}}
\label{app:turnpike_lemmas}

\begin{proof}[Proof of Lemma~\ref{lem:remainder}]
Since the $j$-th block of $\bar\bz+\theta\bh$ equals $\bar z_j+\theta h_j$, the segment lies in $\Tube_\delta\subseteq\Tube_{\bar\delta}$ for all $\theta\in[0,1]$. Further, since $R_k$ depends only on $z_j$ with $j\in\Nb(k)$, only these blocks of $\bh$ enter $\mathcal Q_k(\bh)=\int_0^1[DR_k(\bar\bz+\theta\bh)-DR_k(\bar\bz)]\bh\,d\theta$. By Assumption~\ref{assum:lipschitz} and the Cauchy--Schwarz inequality $\sum_{j\in\Nb(k)}\|h_j\|\le\sqrt3\bigl(\sum_{j\in\Nb(k)}\|h_j\|^2\bigr)^{1/2}$, we see that
\begin{align}
    \|\mathcal Q_k(\bh)\|&\le\int_0^1L_R\,\theta\Bigl(\sum_{j\in\Nb(k)}\|h_j\|\Bigr)\Bigl(\sum_{j\in\Nb(k)}\|h_j\|^2\Bigr)^{1/2}d\theta\\
  &\le C_Q\sum_{j\in\Nb(k)}\|h_j\|^2.
\end{align}
The second inequality in~\eqref{eq:remainder} follows from $\|h_j\|\le\delta$.
\end{proof}

\begin{proof}[Proof of Lemma~\ref{lem:conv}]
It suffices to treat $(a,b)=(1,0)$ and $(a,b)=(0,1)$. In the first case, splitting the sum at $j=k$ gives
\begin{align}
    \sum_{j=0}^N\rho^{|k-j|}\tilde\rho^{\,j}=\tilde\rho^{\,k}\sum_{l=0}^{k}\Bigl(\frac{\rho}{\tilde\rho}\Bigr)^l+\tilde\rho^{\,k}\sum_{l=1}^{N-k}(\rho\tilde\rho)^l\le C_\gamma\tilde\rho^{\,k}.
\end{align}
The second case reduces to the first through $j\mapsto N-j$, and the shift bound follows from $\tilde\rho^{\,k\pm1}\le\tilde\rho^{-1}\tilde\rho^{\,k}$.
\end{proof}

\subsection{Proof of Thm. \ref{thm:existence}}
\label{app:thm_existence}

Let $\mathcal B\coloneqq\{\bh:\|h_k\|\le2CW_k,\ k=0,\dots,N\}$. Define $\|\bh\|_W\coloneqq\max_k\|h_k\|/W_k$, which is a norm because $s>0$ implies $W_k>0$ for all $k$. Setting $\mathcal Q(\bh)\coloneqq\bR(\bar\bz+\bh)-\br-\Kt\bh$ and $T(\bh)\coloneqq-\Kt^{-1}(\br+\mathcal Q(\bh))$, we have $T(\bh)=\bh$ if and only if $\bR(\bar\bz+\bh)=0$, or in other words, if and only if $\bar\bz+\bh$ is a KKT point of~\eqref{prob:P}.

We first verify that $\mathcal B$ lies inside the Lipschitz tube $\Tube_{\bar\delta}$. For any $\bh\in\mathcal B$, $\|h_k\|\le2CW_k\le2Cs\le\bar\delta$ by~\eqref{eq:eps0}, so $\bar\bz+\bh\in\Tube_{\bar\delta}$. By convexity of $\mathcal B$, the segment $\mathbf y_\theta\coloneqq\bar\bz+\bh'+\theta(\bh-\bh')$ also lies in $\Tube_{\bar\delta}$ for all $\bh,\bh'\in\mathcal B$ and $\theta\in[0,1]$.

Next, we derive a Lipschitz bound on $\mathcal Q$ over $\mathcal B$. Let $\bh,\bh'\in\mathcal B$ and $\boldsymbol\Delta\coloneqq\bh-\bh'$, so that $\mathcal Q(\bh)-\mathcal Q(\bh')=\int_0^1[D\bR(\mathbf y_\theta)-\Kt]\boldsymbol\Delta\,d\theta$. Since $R_k$ depends only on the blocks in $\Nb(k)$, Assumption~\ref{assum:lipschitz} gives
\begin{align}
\nonumber
    &\|\mathcal Q_k(\bh)-\mathcal Q_k(\bh')\| \\
    \le{} \ &L_R\max_{\theta\in[0,1]}\Bigl(\sum_{l\in\Nb(k)}\|h'_l+\theta\Delta_l\|\Bigr) \cdot\sum_{l\in\Nb(k)}\|\Delta_l\|.
\end{align}
Here $\|h'_l+\theta\Delta_l\|\le2CW_l\le2Cs$, and by Lemma~\ref{lem:conv}, $\|\Delta_l\|\le W_l\|\boldsymbol\Delta\|_W\le\tilde\rho^{-1}W_k\|\boldsymbol\Delta\|_W$ for $l\in\Nb(k)$. Since $|\Nb(k)|\le3$, it follows that
\begin{equation}
  \label{eq:Q_lip}
  \|\mathcal Q_k(\bh)-\mathcal Q_k(\bh')\|\le\frac{18\,CL_Rs}{\tilde\rho}\,W_k\,\|\boldsymbol\Delta\|_W.
\end{equation}
Applying~\eqref{eq:kkt_decay} together with~\eqref{eq:Q_lip} and Lemma~\ref{lem:conv} then yields
\begin{align}
    \bigl\|[T(\bh)-T(\bh')]_k\bigr\|&\le C\sum_{j=0}^N\rho^{|k-j|}\frac{18\,CL_Rs}{\tilde\rho}W_j\|\boldsymbol\Delta\|_W\\
  &\le\frac{18\,C^2C_\gamma L_Rs}{\tilde\rho}\,W_k\,\|\boldsymbol\Delta\|_W,
\end{align}
so that $\|T(\bh)-T(\bh')\|_W\le\frac12\|\bh-\bh'\|_W$ by~\eqref{eq:eps0}. Since $\mathcal Q(0)=0$, we have $T(0)=-\Kt^{-1}\br$, and~\eqref{eq:linear_response} with $\rho<\tilde\rho$ gives $\|T(0)\|_W\le C$. Combining this with the contraction bound yields $\|T(\bh)\|_W\le\|T(0)\|_W+\frac12\|\bh\|_W\le2C$ for all $\bh\in\mathcal B$, showing that $T$ maps $\mathcal B$ into itself. Since $\mathcal B$ is a closed subset of a finite-dimensional normed space, Banach's fixed-point theorem guarantees a unique fixed point $\bh^\star\in\mathcal B$. Setting $\bz^\star\coloneqq\bar\bz+\bh^\star$ establishes~(i) and the first claim of~(ii). Moreover, if $\bz$ is any KKT point in $\Tube_\delta$ with $\delta\le\delta_0$, then Thm. \ref{thm:turnpike} implies $\bz-\bar\bz\in\mathcal B$, forcing $\bz=\bz^\star$ and completing~(ii).

Finally, to prove~(iii), let $E\coloneqq D\bR(\bz^\star)-\Kt$ with block rows $E_k$. By Assumption~\ref{assum:lipschitz}, $\|E_k\|\le L_R\sum_{l\in\Nb(k)}\|h_l^\star\|\le6CL_Rs$. Since $E_k$ acts only on $\Nb(k)$, $\|E\mathbf v\|^2\le(6CL_Rs)^2\sum_k\sum_{l\in\Nb(k)}\|v_l\|^2\le3(6CL_Rs)^2\|\mathbf v\|^2$, so $\|E\|\le6\sqrt3\,CL_Rs$. On the other hand, applying the Schur test to the symmetric matrix $\Kt^{-1}$ via~\eqref{eq:kkt_decay} gives $\|\Kt^{-1}\|\le\max_i\sum_j\|[\Kt^{-1}]_{ij}\|\le C(1+\rho)/(1-\rho)$. Under the hypothesis of~(iii), $\|E\|\,\|\Kt^{-1}\|<1$, so $\Kt+tE$ forms a continuous path of symmetric nonsingular matrices for $t\in[0,1]$, meaning $\Kt$ and $D\bR(\bz^\star)=\Kt+E$ share the same inertia. By Prop. \ref{prop:usosc}, $\bar H$ is positive definite over $\ker\bar A$, and $\bar A$ has full row rank (Prop. \ref{prop:ulicq}), so the KKT inertia theorem~\cite[Thm. 2.1]{gould1985practical} implies that $\Kt$ has $N(n+m)$ positive and $Nn$ negative eigenvalues. Since $D\bg(\bw^\star)$ also has full row rank (Sec. \ref{sec:problem}), \cite[Thm. 2.1]{gould1985practical} shows that $\nabla^2_{\bw\bw}\mathcal L(\bw^\star,\blambda^\star)$ is positive definite over $\ker D\bg(\bw^\star)$. Thus, the second-order sufficient condition holds at $\bw^\star$, proving that $\bw^\star$ is a strict local minimizer of~\eqref{prob:P}.

\subsection{Proof of Prop. \ref{prop:value_storage}}\label{app:prop_value}

\emph{Derivation of the Hessian identity in Sec. \ref{sec:value}.}
Let $\bar\ell(x,u)=\ell(x,u)-\ell(\bar x,\bar u)+S(x)-S(f(x,u))$ with $\nabla S(\bar x)=-\bar\lambda$ and $P=\nabla^2S(\bar x)$. Since $f(\bar x,\bar u)=\bar x$, the chain rule gives
\begin{align}
    \nabla\bar\ell(\bar x,\bar u)&=\nabla\ell(\bar x,\bar u)+\begin{bmatrix}(I-\bar F^\top)\nabla S(\bar x)\\ -\bar G^\top\nabla S(\bar x)\end{bmatrix} \\
    &=\begin{bmatrix}\nabla_x\ell+\bar F^\top\bar\lambda-\bar\lambda\\ \nabla_u\ell+\bar G^\top\bar\lambda\end{bmatrix} \\
\label{Eqn: App, Derivation of Hessian Identity in Prop value_storage}
    &= 0,
\end{align}
where \eqref{Eqn: App, Derivation of Hessian Identity in Prop value_storage} is the stationarity condition of the steady state. For the second derivative, the chain rule for $S\circ f$ at $(\bar x,\bar u)$ gives
\begin{subequations}
\begin{align}
\nonumber
    &\nabla^2(S\circ f)(\bar x,\bar u) \\
    = \ &[\bar F\ \bar G]^\top P\,[\bar F\ \bar G]+\sum_i\partial_iS(\bar x)\,\nabla^2f_i(\bar x,\bar u) \\
    = \ &[\bar F\ \bar G]^\top P\,[\bar F\ \bar G]-\sum_i\bar\lambda_i\nabla^2f_i(\bar x,\bar u).
\end{align}
\end{subequations}
The second-derivative terms of $f$ thus enter $\nabla^2\bar\ell$ with the sign that completes $\nabla^2\ell$ to the Lagrangian Hessian,
\begin{align}
\nonumber
    &\nabla^2\bar\ell(\bar x,\bar u)\\
    \ = &
    \nabla^2\ell+\sum_i\bar\lambda_i\nabla^2f_i + \operatorname{diag}(P,0)-[\bar F\ \bar G]^\top P\,[\bar F\ \bar G]\\
    = \ &\widetilde H_{ss}(P).
\end{align}

\emph{Proof of~(i).}
Take $S=-V_\infty$, so that $\bar\ell=\mathcal A$ and $\nabla S(\bar x)=-\bar\lambda$. By the derivation above, $\nabla\mathcal A(\bar x,\bar u)=0$ and $\nabla^2\mathcal A(\bar x,\bar u)=\widetilde H_{ss}(-P_V)\eqqcolon H$. Since $\mathcal A\ge0$ and $\mathcal A(\bar x,\bar u)=0$, we have $H\succeq0$. Partition $H$ as follows:
\begin{equation*}
H=\begin{bmatrix}H_{xx}&H_{xu}\\H_{ux}&H_{uu}\end{bmatrix}.
\end{equation*}
Since $-V_\infty(x)$ does not depend on $u$,  $H_{uu}=\nabla^2_{uu}[\ell+V_\infty\circ f](\bar x,\bar u)=M_\infty$. By the Bellman equation, $\mathcal A(x,\pi_\infty(x))=0$ for all $x$ near $\bar x$. Fix $\delta x$ and let $v\coloneqq(\delta x,-K_\infty\delta x)$. Since $\pi_\infty$ is $C^1$ with $D\pi_\infty(\bar x)=-K_\infty$, we have $\pi_\infty(\bar x+s\,\delta x)-\bar u=-sK_\infty\delta x+o(s)$. A second-order Taylor expansion of $\mathcal A$ at $(\bar x,\bar u)$, where $\mathcal A$ and $\nabla\mathcal A$ vanish, gives
\begin{equation*}
0=\mathcal A\bigl(\bar x+s\,\delta x,\pi_\infty(\bar x+s\,\delta x)\bigr)=\tfrac{s^2}{2}\,v^\top Hv+o(s^2).
\end{equation*}
Hence $v^\top Hv=0$ for every $\delta x$, and since $H\succeq0$, this forces $H\begin{bsmallmatrix}I\\-K_\infty\end{bsmallmatrix}=0$. The second block row gives $H_{ux}=M_\infty K_\infty$, so $H_{xu}=K_\infty^\top M_\infty$, and the first block row gives $H_{xx}=H_{xu}K_\infty=K_\infty^\top M_\infty K_\infty$. This is~\eqref{eq:adv_hessian}. Its rank is at most $m$ because $M_\infty$ is $m\times m$, and it vanishes along $\delta u=-K_\infty\delta x$ because $[K_\infty\ I]\,v=0$.

\emph{Proof of~(ii).}
Since $\rho(F_{\rm cl})<1$, the Lyapunov equation $\Omega-F_{\rm cl}^\top\Omega F_{\rm cl}=I$ has the unique solution $\Omega=\sum_{k\ge0}(F_{\rm cl}^\top)^kF_{\rm cl}^k\succeq I$. In particular, $(\bar F,\bar G)$ is stabilizable. The map $P\mapsto\widetilde H_{ss}(P)$ is affine, so
\begin{subequations}
\begin{align}
    \widetilde H_{ss}(P_\eta) &= \widetilde H_{ss}(-P_V)+\eta B, \\
    B &= \operatorname{diag}(\Omega,0)-[\bar F\ \bar G]^\top\Omega\,[\bar F\ \bar G].
\end{align}
\end{subequations}
Conjugate with the invertible matrix $T=\begin{bsmallmatrix}I&0\\-K_\infty&I\end{bsmallmatrix}$, which maps the coordinates $(\delta x,\,\delta u+K_\infty\delta x)$ back to $(\delta x,\delta u)$. By item~(i), $[K_\infty\ I]\,T=[0\ I]$, so $T^\top\widetilde H_{ss}(-P_V)T=\operatorname{diag}(0,M_\infty)$. Next, $T^\top\operatorname{diag}(\Omega,0)T=\operatorname{diag}(\Omega,0)$, because $T$ does not change the $x$-component, and $[\bar F\ \bar G]\,T=[F_{\rm cl}\ \bar G]$. Together with the Lyapunov equation, this gives
\begin{align}
    T^\top B\,T &= \begin{bmatrix}\Omega-F_{\rm cl}^\top\Omega F_{\rm cl}&-F_{\rm cl}^\top\Omega\bar G\\ -\bar G^\top\Omega F_{\rm cl}&-\bar G^\top\Omega\bar G\end{bmatrix} \\
    &= \begin{bmatrix}I&-F_{\rm cl}^\top\Omega\bar G\\ -\bar G^\top\Omega F_{\rm cl}&-\bar G^\top\Omega\bar G\end{bmatrix},
\end{align}
and therefore
\begin{equation}
T^\top\widetilde H_{ss}(P_\eta)\,T=\begin{bmatrix}\eta I&-\eta F_{\rm cl}^\top\Omega\bar G\\ -\eta\bar G^\top\Omega F_{\rm cl}&M_\infty-\eta\bar G^\top\Omega\bar G\end{bmatrix}.
\end{equation}
For $\eta>0$, 
the above matrix is positive definite if and only if its Schur complement, given by \eqref{Eqn: App, Schur complement}, is positive definite:
\begin{subequations}
\begin{align}
\label{Eqn: App, Schur complement}
    &M_\infty-\eta\bar G^\top\Omega\bar G-\eta\,\bar G^\top\Omega F_{\rm cl}F_{\rm cl}^\top\Omega\bar G=M_\infty-\eta Z, \\ 
    &Z := \bar G^\top\Omega\bar G+\bar G^\top\Omega F_{\rm cl}F_{\rm cl}^\top\Omega\bar G\succeq0 .
\end{align}
\end{subequations}
We have $M_\infty - \eta Z \succ 0$ for $\eta\|Z\|<\lambda_{\min}(M_\infty)$, that is, for $\eta<\eta_{\max}=\lambda_{\min}(M_\infty)/\|Z\|$. Since $T$ is invertible, $\widetilde H_{ss}(P_\eta)\succ0$ for every $\eta\in(0,\eta_{\max})$, so~\eqref{eq:SD} holds for some $\nu>0$ (take $\nu$ at most the smallest eigenvalue of $\widetilde H_{ss}(P_\eta)$).

If $\bar H_N\succeq P_V$, then $\widetilde H_N(P_\eta)=\bar H_N+P_\eta=(\bar H_N-P_V)+\eta\Omega\succeq\eta\Omega\succ0$ for every $N$ and every $\eta>0$, so the terminal condition holds. For the initial block, $\widetilde H_0(P_\eta)=\bar H_0-G_0^\top P_\eta G_0=\bigl(\bar H_0+G_0^\top P_VG_0\bigr)-\eta\,G_0^\top\Omega G_0$. If $\bar H_0+G_0^\top P_VG_0\succ0$, then $\widetilde H_0(P_\eta)\succ0$ for all $\eta<\eta_0\coloneqq\lambda_{\min}(\bar H_0+G_0^\top P_VG_0)/\|G_0^\top\Omega G_0\|$ (with $\eta_0=\infty$ if $G_0=0$).

To conclude, for every $\eta\in(0,\min\{\eta_{\max},\eta_0\})$, the matrix $P_\eta$ satisfies the curvature condition of Assumption~\ref{assum:dissipativity} on all three blocks. Together with the stabilizability of $(\bar F,\bar G)$ shown above, this proves~(ii).

\section*{References}
\vspace{-5mm}
\bibliography{references}   
\bibliographystyle{IEEEtran}

\makeatletter
\def\@IEEEBIOskipN{1.5\baselineskip}
\makeatother
\begin{IEEEbiography}
[{\includegraphics[width=1in,height=1.25in,clip,keepaspectratio]{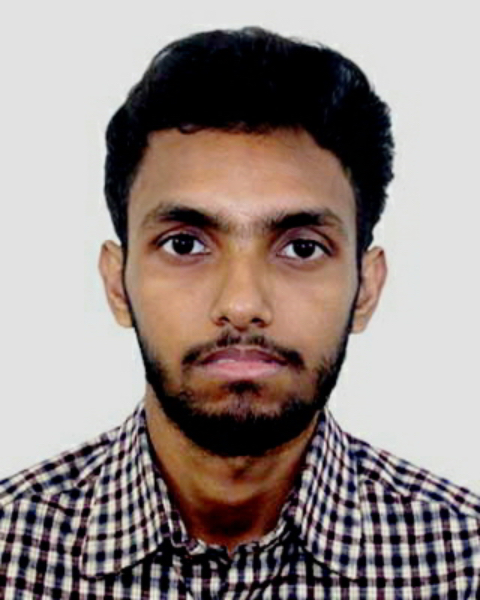}}]{Mainak Pal}
is currently a Ph.D. candidate in Electrical and Computer Engineering at Purdue University, West Lafayette, IN, USA, under the supervision of Prof. Vijay Gupta. He received the B.E. (Hons.) degree in Electronics and Telecommunication Engineering from Jadavpur University, Kolkata, India, in 2021, and the M.S. degree in Electrical and Computer Engineering from Purdue University in 2026. From 2021 to 2022, he was a Data Scientist with the Analytics and Insights team at Tata Steel, India. His research interests include optimal control, reinforcement learning, and multi-agent systems, with a focus on theoretically grounded algorithms for sequential decision-making under real-world constraints.
\end{IEEEbiography}

\begin{IEEEbiography}
[{\includegraphics[width=1in,height=1.25in,clip,keepaspectratio]{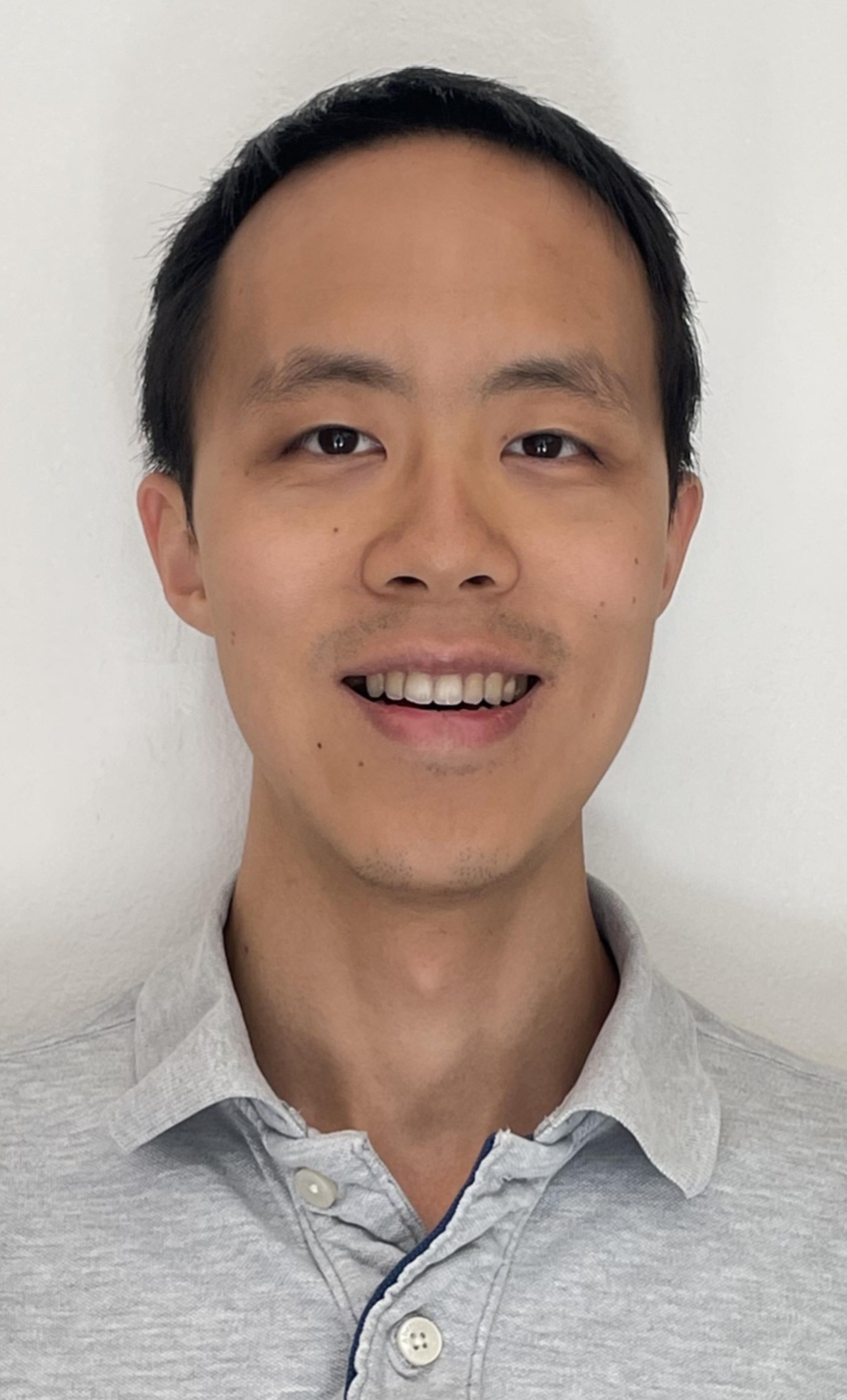}}]{Chih-Yuan Chiu}
is an Incoming Assistant Professor at the Georgia Institute of Technology, in the School of Electrical and Computer Engineering, where he is currently a Research Engineer II. His research develops game-theoretic and optimization-based algorithms for trustworthy multi-agent systems, with a focus on enabling safe, efficient, and equitable interactions in modern transportation systems. By integrating tools from game theory, control, optimization, learning, and robotics, he seeks to understand how autonomous agents and human decision-makers interact, predict their responses to one another, and design algorithms and incentives that shape these interactions toward desirable outcomes.
\end{IEEEbiography}

\begin{IEEEbiography}[{\includegraphics[width=1in,height=1.25in,clip,keepaspectratio]{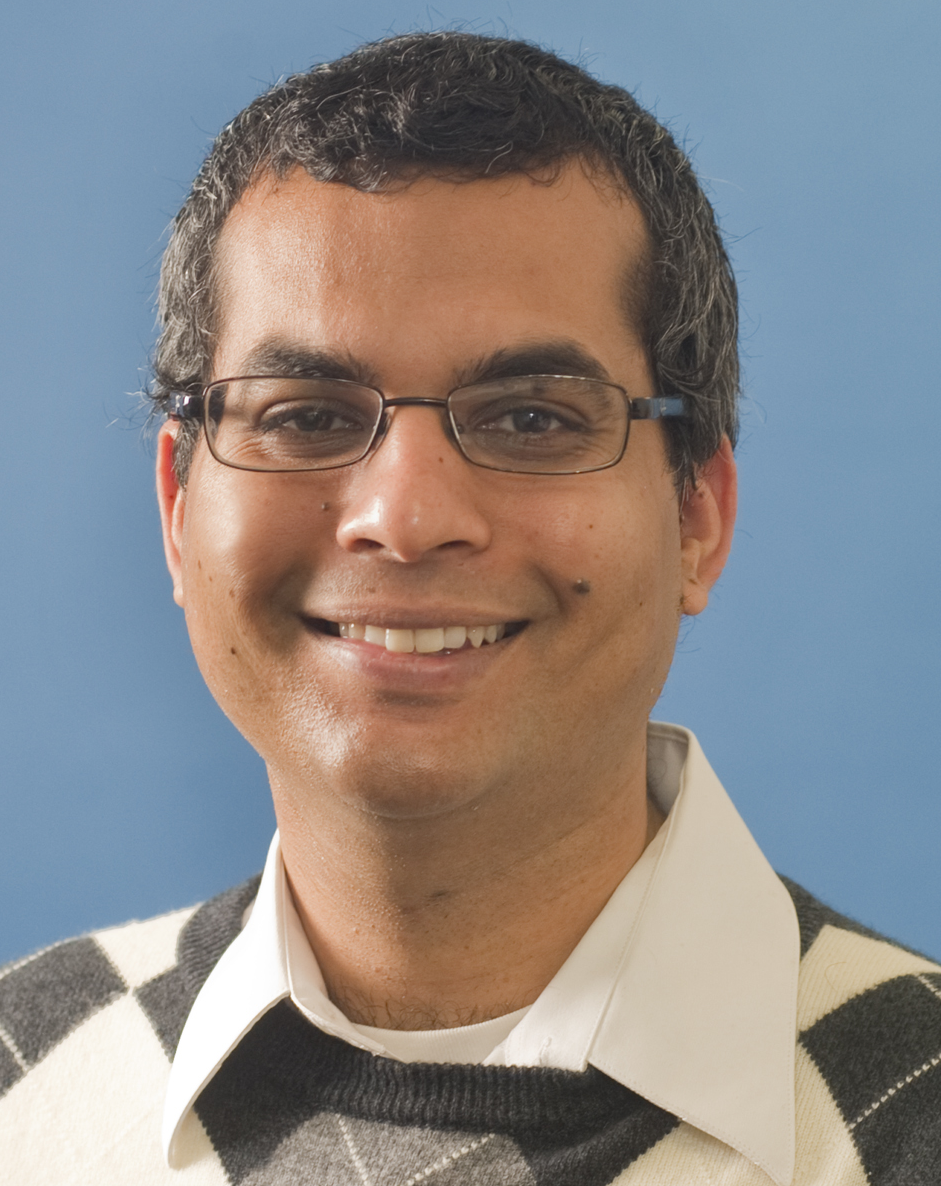}}]{Vijay Gupta} is an Elmore Professor of Electrical and Computer Engineering at the Purdue University. He received his B. Tech degree at Indian Institute of Technology, Delhi, and his M.S. and Ph.D. at California Institute of Technology, all in Electrical Engineering. He received the 2018 Antonio J Rubert Award from the IEEE Control Systems Society and the 2013 Donald P. Eckman Award from the American Automatic Control Council. His research interests are broadly at the interface of communication, control, distributed computation, and human decision making
\end{IEEEbiography}

\end{document}